\documentclass[11pt]{article}
\usepackage[T1]{fontenc}
\usepackage{lmodern}
\usepackage[margin=1in]{geometry}
\usepackage{amsmath,amssymb,amsthm,mathtools}
\usepackage{bm}
\usepackage{microtype}
\usepackage{placeins}
\usepackage{tikz}
\usetikzlibrary{arrows.meta}
\definecolor{ubBlue}{HTML}{246B87}
\definecolor{ubOrange}{HTML}{A96319}
\definecolor{ubGray}{HTML}{737980}
\tikzset{
 ub vertex/.style={circle,draw,minimum size=6.5mm,inner sep=1pt},
 ub rejected/.style={ub vertex,rectangle},
 ub blue/.style={draw=ubBlue,fill=ubBlue!12},
 ub added/.style={draw=ubOrange,fill=ubOrange!15},
 ub muted/.style={draw=ubGray,fill=ubGray!8,text=ubGray},
 ub edge/.style={line width=.65pt},
 ub call/.style={ub edge,-{Stealth[length=2mm]}},
}
\usepackage[hidelinks]{hyperref}
\newtheorem{theorem}{Theorem}[section]
\newtheorem{lemma}[theorem]{Lemma}

\newcommand{\E}{\mathbb E}
\newcommand{\Prb}{\mathbb P}
\newcommand{\rv}[1]{\bm{#1}}
\newcommand{\cR}{\mathcal R}

\newcommand{\cZ}{\mathcal Z}
\newcommand{\Adm}{\operatorname{Adm}}
\newcommand{\Vset}{\mathcal V}
\newcommand{\Cset}{\mathcal C}

\newcommand{\poly}{\mathrm{poly}}
\usepackage{xcolor}
\usepackage{todonotes}

\title{The Local Probe Complexity of Maximal Independent Set}
\author{
    Peter Kiss\thanks{Supported by the Austrian Science Fund (FWF), Grant Number 10.55776/ESP6088024} \\ University of Vienna \\ \texttt{peter.kiss@univie.ac.at}
    \and
    Yuichi Yoshida\thanks{Supported by JSPS KAKENHI Grant Numbers 25K24465 and 26K21777}\\
    National Institute of Informatics\\
    \texttt{yyoshida@nii.ac.jp}}
\date{}
\begin{document}
\maketitle
\begin{abstract}

We study the probe complexity of adaptive Local Computation Algorithms (LCA) for maximal independent set (MIS) on an $n$-vertex graph of maximum degree $\Delta$. We show that the standard LCA implementation of the randomized greedy MIS algorithm requires in expectation $O(\Delta^6)$ (or $O(\Delta^6 \log n)$ with high probability) adjacency list probes when evaluated on any vertex of the input graph. Applied to line graphs, this upper bound resolves a question highlighted by Behnezhad (FOCS 2021) on the local probe complexity of randomized greedy maximal matching.

We further show that for any sufficiently large $\Delta$ and MIS LCA $\mathcal A$, there exists an input graph $G$ with maximum degree $\Delta$ such that $\mathcal A$ completes in expectation $\Omega(\Delta^{3/2})$ adjacency list probes when evaluated on some vertices of $G$. This result represents the first superlinear in $\Delta$ probe complexity lower bound for adaptive MIS LCAs.

\end{abstract}
\thispagestyle{empty}
\newpage
\tableofcontents
\thispagestyle{empty}
\newpage
\setcounter{page}{1}

\section{Introduction}\label{sec:intro}


We study the probe complexity of local computation algorithms (LCAs)~\cite{RTVX11,ARVX12} for the maximal independent set (MIS) problem. An MIS of a graph $G = (V,E)$ is an independent set $I \subseteq V$ that is also a dominating set: every vertex $v \in V \setminus I$ has a neighbor in $I$. The goal of an MIS LCA is to determine whether a given vertex $v \in V$ belongs to a fixed MIS of the graph using a small number of adjacency list probes to $G$.


More formally, we consider \emph{adaptive zero-error stateless} LCAs. We assume that, regardless of the queried vertex, the algorithm has access to a shared random tape $\rv{r}$, whose realization we denote by $r$. By adaptively probing the adjacency lists of the graph, the algorithm must determine whether the queried vertex belongs to an MIS uniquely determined by the adjacency lists of $G$, the realization $r$, and the underlying MIS algorithm. For every input graph and adjacency-list ordering, with probability one over the shared tape $\rv{r}$, all vertex queries must terminate and their answers must be consistent with the same MIS.


In this work, we establish upper and lower bounds on the probe complexity of MIS LCAs. For the upper bound, we analyze the standard LCA implementation of the \emph{randomized greedy} MIS algorithm (RGMIS) with caching and early stopping. RGMIS assigns each vertex in $V$ a rank drawn independently and uniformly from $(0,1)$ and processes the vertices in increasing rank order. Starting with an empty independent set $I$, it greedily adds a vertex $v$ to $I$ whenever $v$ has no neighbor in $I$. The LCA implementation we analyze recursively evaluates lower-ranked neighbors in increasing rank order, \emph{stopping early} as soon as an accepted neighbor is found and \emph{caching} membership decisions within each query. Our upper bound holds for every fixed query vertex, with expectation taken over the random ranks. Our lower bound applies to every adaptive zero-error stateless MIS LCA, regardless of which MIS it computes.


\subsection{Local Computation of MIS} 

Existing work on the local probe complexity of MIS follows two main directions. The first, initiated by Nguyen and Onak~\cite{NO08}, studies the probe complexity of a fixed vertex. The second seeks to bound the probe complexity simultaneously for all vertices, a stronger guarantee that is central to the study of LCAs. Rubinfeld et al.~\cite{RTVX11} and Alon et al.~\cite{ARVX12} introduced the LCA model and established the first general upper bounds for MIS LCAs in this setting.

Nguyen and Onak~\cite{NO08} established a $2^{O(\Delta)}$ upper bound on the expected probe complexity of the RGMIS LCA for every fixed query vertex, without requiring caching or early stopping. Yoshida, Yamamoto, and Ito~\cite{YYI09} showed that the RGMIS LCA using early stopping requires $O(\Delta^2)$ adjacency list probes when the input vertex is sampled uniformly at random and the adjacency lists of vertices are in rank-increasing order\footnote{The result of \cite{YYI09} bounds the expected number of recursive calls of the RGMIS LCA by $O(\Delta)$ over the randomization of the vertex ranks and the queried vertex. An additional factor of $\Delta$ in the probe complexity comes from the LCA having to enumerate the neighborhoods of the queried vertices.}. This average-case perspective has proved influential, underpinning a series of work on sublinear algorithms for maximum matching~\cite{BhattacharyaKS23a,BhattacharyaKS23b,Behnezhad21,BehnezhadRR23,BehnezhadRRS23,MahabadiRT25}, earth mover's distance~\cite{0001R24}, and MIS size estimation~\cite{MahabadiRTV26,kiss2026fastersublinearmaximalindependent,mahabadi2026improvedsublinearalgorithmsmaximal}. Dalirrooyfard, Makarychev, and Mitrovi\'c~\cite{DalirrooyfardMM26} recently recovered the same $O(\Delta^2)$ bound through a simplified analysis.

By a simple application of Markov's inequality and a union bound, an expected probe complexity upper bound of $Q$ for every fixed vertex yields an upper bound of $O(Qn)$ for all vertices simultaneously with constant probability. However, this conversion incurs a factor linear in $n$, giving a weak probe complexity guarantee for LCAs.
Rubinfeld et al. and Alon et al. showed that this dependence on $n$ can be reduced to $\poly(\log n)$, by presenting an MIS LCA with probe complexity $\Delta^{O(\Delta \log \Delta)} \poly(\log n)$ across all vertices with high probability. Their algorithm is based on a local implementation of Luby's distributed MIS algorithm. This was later improved by Vardi and Reingold \cite{ReingoldV16} to $O(2^{O(\Delta)} \poly( \log n))$ by showing that the per vertex bound of Nguyen and Onak concentrates around its expectation across all vertices, for a modified variant of the RGMIS LCA.

Subsequent work improved the dependence on $\Delta$ by developing new underlying algorithms. Levi, Rubinfeld, and Yodpinyanee~\cite{LeviRY17} obtained an MIS LCA with probe complexity $\Delta^{O(\log^{2}\Delta)}\operatorname{poly}(\log n)$. Ghaffari~\cite{Ghaffari16} and Ghaffari and Uitto~\cite{GhaffariU19} further improved this bound to $\Delta^{O(\log\Delta)}\operatorname{poly}(\log n)$ and $\Delta^{O(\log\log\Delta)}\operatorname{poly}(\log n)$, respectively. 

In a breakthrough result, Ghaffari~\cite{Gha22} obtained the first MIS LCA with expected probe complexity $\operatorname{poly}(\Delta)$ for every fixed vertex and $\operatorname{poly}(\Delta)\log n$ simultaneously for all vertices with high probability. The algorithm relies on an efficient local simulation of a distributed MIS algorithm specifically designed for this purpose. The polynomial exponent is large and, as noted in~\cite[Section~1.2]{Gha22}, was not optimized.

\subsection{Our Contributions}

Motivated by the current state of the MIS LCA literature, we answer three natural open questions. 
First, as asked by Ghaffari~\cite{Gha22}, can MIS be computed locally with a low-degree polynomial dependence on $\Delta$? It appears unlikely that the local computation of MIS inherently requires unusually high polynomial terms. Reducing the polynomial exponent may make MIS LCAs more applicable as subroutines in related settings, such as for sublinear graph estimation algorithms as discussed above.

Second, the strongest known probe bounds rely on specialized algorithms designed for efficient local computation. This raises the question of whether the additional algorithmic complexity is necessary, or whether a simple, standard algorithm can achieve comparable or better probe bounds.

We resolve the first two questions by showing that the standard LCA implementation of RGMIS with caching and early stopping has expected probe complexity $O(\Delta^6)$ for all vertices of the graph, where the expectation is taken over the ranks of the vertices\footnote{A refinement of the analysis, omitted here, improves the exponent from $6$ to $5.891382$.}. We further obtain a high-probability bound of $O(\Delta^6\log n)$.



\begin{theorem}\label{thm:main}
Let $G = (V,E)$ be a simple $n$-vertex graph of maximum degree at most $\Delta$. For every vertex $v \in V(G)$ and every $\delta \in (0,1)$, the RGMIS LCA with caching and early stopping (formally defined in Section~\ref{sec:preliminaries}) answers a membership query using
\[
O\!\left(\Delta^6\bigl(1+\ln\frac{n}{\delta}\bigr)\right)
\]
adjacency list probes for all vertices $v \in V$ with probability at least $1-\delta$.
\end{theorem}


To our knowledge, no superlinear lower bound in $\Delta$ was previously known for the expected probe complexity of general adaptive MIS LCAs. Our third question is whether an MIS LCA can achieve nearly linear expected probe complexity at every fixed vertex, or whether a polynomially superlinear dependence on $\Delta$ is unavoidable. A construction of Kapralov et al.~\cite{KapralovMNT20} provides evidence for the latter possibility: for the RGMIS LCA, it yields an expected probe complexity lower bound of $\Omega(\Delta^3/\log\Delta)$ at a particular vertex. We establish a general obstruction by proving an $\Omega(\Delta^{3/2})$ lower bound on the worst-case expected probe complexity of adaptive, zero-error, stateless MIS LCAs.

\begin{theorem}\label{thm:arbitrary-mis-lower}
For every sufficiently large integer $\Delta$ and every possibly randomized, adaptive, zero-error, stateless MIS LCA $\mathcal A$, there exist a finite simple graph $G$ of maximum degree at most $\Delta$ and a vertex $v \in V(G)$ such that the probe complexity of $\mathcal A$ on input $(G,v)$ is $\Omega(\Delta^{3/2})$ with constant probability. 
\end{theorem}

Existing lower bounds for MIS LCAs are incomparable with Theorem~\ref{thm:arbitrary-mis-lower}. G\"o\"os et al.~\cite{GHLMS16} have shown a probe lower bound of $\Omega(\log^* n)$ for the worst-case complexity of deterministic stateless MIS LCAs. A lower bound of $\Delta^{\Omega(\log \Delta \log \log \Delta)}$ was shown by Azarmehr et al.~\cite{ABGS25} for non-adaptive MIS LCAs. Neither of these results have implications for randomized adaptive LCAs.

\paragraph{Implications of Our Results.} The analysis behind Theorem~\ref{thm:main} bounds the number of vertices evaluated by the RGMIS LCA throughout the recursion starting from any vertex by $O(\Delta^5)$ in expectation. In turn, when applied to a line graph, the theorem bounds the expected probe complexity of the randomized maximal matching LCA by $O(\Delta^6 \log n)$ which has maximum degree $O(\Delta)$ and $O(n^2)$ vertices. Reading the lists of an evaluated edge's two endpoints costs $O(\Delta)$ probes, so the stated bounds count probes to the original graph. This resolves the open question of Behnezhad \cite{Behnezhad21} asking for a $\operatorname{poly}(\Delta)$ upper bound on the same quantity. Note that the $\operatorname{\poly(\Delta)}$ MIS LCA of Ghaffari's functions as a $\operatorname{poly}(\Delta)$ maximal matching LCA through the same reduction.

LCAs for maximal matching also serve as subroutines in local Lipschitz
filters, with applications to tolerant testing and differential
privacy~\cite{LLRV25}, and in local correction for proper learning
of monotone functions~\cite{LRV22}. In the latter construction, matching
edges select disjoint pairs of comparable elements whose labels violate
monotonicity; swapping the labels on these pairs performs one step of
local correction. An LCA for maximal matching lets the correction
procedure determine which swap affects a queried element.
The resulting oracle complexity must additionally account for access
to the auxiliary graphs used by the reductions. Standard reductions also turn LCAs for MIS into LCAs for vertex coloring
with $\Delta+1$ colors~\cite{Gha22}. Algorithms for MIS underlie LCAs for
scheduling broadcasts in radio networks as well~\cite{RTVX11}.
These connections suggest that our improved bounds for MIS and maximal
matching LCAs may also lead to lower probe complexity in these applications.

\subsection{Technical overview}\label{sec:technical-overview}

\subsubsection{Upper bound for randomized greedy MIS}
\label{sec:upper-overview}

Our analysis focuses on bounding the number of distinct vertices evaluated by
the RGMIS LCA starting from any vertex. Caching ensures that each vertex is
evaluated only once within a query: subsequent calls return its stored answer
without further probes or recursive evaluations. The LCA retrieves each
evaluated vertex's degree and adjacency list once, so the probe complexity is
at most $\Delta+1$ times the number of distinct evaluated vertices.


\paragraph{Accounting for early stopping.}

In our analysis we increase the rank of the initially queried vertex to one. Observe that this can't decrease the probe complexity and all other ranks remain independent uniform variables in $(0,1)$ under this perturbation.
Let $\rv{\tau}(u)$ be the \emph{elimination time} of $u$, namely the
time at which $u$ is accepted or first blocked by an accepted neighbor.
Neighbors are evaluated in increasing rank order, and early stopping ends
the evaluation of a rejected vertex at its first accepted neighbor.
Thus every recursive call from $u$ is to a vertex whose rank is at most
$\rv{\tau}(u)$. For each such call $u\to w$, we have
\[
 \rv{\tau}(w)\le\rv{r}(w)\le\rv{\tau}(u),
 \qquad \rv{r}(w)<\rv{r}(u).
\]
Let $\rv{\cR}$ be the set of evaluated vertices when the LCA queries $v$. For $0\le t<1$, let
$\rv{H}_t$ be the graph induced by vertices with $\rv{\tau}(u)>t$, and put
$\rv{P}_t\coloneqq\rv{\cR}\cap V(\rv{H}_t)$. The inequalities above imply that
if a vertex belongs to $\rv{P}_t$, so do all its ancestors in the evaluation DAG rooted at $v$. Hence, every nonempty $\rv{P}_t$ contains $v$, and the vertices of $\rv{P}_t \setminus \{v\}$ must have a higher-ranked neighbor in $\rv{P}_t$. 
These conditions allow us to apply the weighted sum lemma below to
$\rv{P}_t$ whenever it is nonempty.



\begin{figure}[!htbp]
\centering
\begin{tikzpicture}[font=\small,x=.8cm,y=.8cm]
 \node at (2.4,4.1) {Query in $G$};
 \node[ub rejected,ub blue] (v) at (2.4,1.9) {$v$};
 \node[ub rejected,ub blue] (x) at (1,.4) {$x$};
 \node[ub rejected,ub blue] (z) at (3.8,.4) {$z$};
 \node[ub vertex,ub blue] (y) at (2.4,-1.1) {$y$};
 \node[ub vertex,ub blue] (w) at (0,3.1) {$w$};
 \node[ub vertex,ub muted,dashed] (h) at (4.8,3.1) {$h$};
 \draw[ub call] (v) -- (x);
 \draw[ub call] (x) -- (y);
 \draw[ub call] (v) -- (z);
 \draw[ub call,densely dotted] (z) -- (y);
 \draw[ub call] (v) -- (w);
 \draw[ub edge,ubGray] (v) -- (h);
 \node[align=center,anchor=south] at (2.4,2.45) {$r=1$\\$\tau=0.85$};
 \node[align=center,anchor=east] at (.45,.4) {$r=0.65$\\$\tau=0.1$};
 \node[align=center,anchor=west] at (4.35,.4) {$r=0.75$\\$\tau=0.1$};
 \node[align=center,anchor=north] at (2.4,-1.65) {$r=0.1$\\$\tau=0.1$};
 \node[align=center,anchor=north] at (0,2.55) {$r=0.85$\\$\tau=0.85$};
 \node[align=center,anchor=north] at (4.8,2.55) {$r=0.95$\\$\tau=0.95$};
 \node at (2.4,-3.6) {$\cR=\{v,x,y,z,w\}$};
 \draw[-{Stealth[length=2mm]},ubGray] (6.3,.4) -- (7.7,.4)
       node[midway,above,font=\footnotesize] {time $0.2$};
 \begin{scope}[shift={(8.4,0)}]
  \node at (2.4,4.1) {$H_{0.2}$ and $P_{0.2}$};
  \node[ub rejected,ub blue] (rv) at (2.4,1.9) {$v$};
  \node[ub vertex,ub blue] (rw) at (0,3.1) {$w$};
  \node[ub vertex,ub muted,dashed] (rh) at (4.8,3.1) {$h$};
  \draw[ub call] (rv) -- (rw);
  \draw[ub edge,ubGray] (rv) -- (rh);
  \node[align=center,anchor=south] at (2.4,2.45) {$r=1$\\$\tau=0.85$};
  \node[align=center,anchor=north] at (0,2.55) {$r=0.85$\\$\tau=0.85$};
  \node[align=center,anchor=north] at (4.8,2.55) {$r=0.95$\\$\tau=0.95$};
  \node[text=ubBlue] at (2.4,.4) {$P_{0.2}=\{v,w\}$};
  \node at (2.4,-.35) {$V(H_{0.2})=\{v,w,h\}$};
 \end{scope}
\end{tikzpicture}
\caption{Ranks, elimination times, and evaluated vertices under a rank
assignment $r$. Circles and squares stand for accepted and rejected vertices respectively. Blue vertices belong to $\cR$; the dashed outline marks
$h\notin\cR$. Solid arrows stand for the first calls, and the dotted arrow returns
a cached answer. }
\label{fig:elimination-example}
\end{figure}
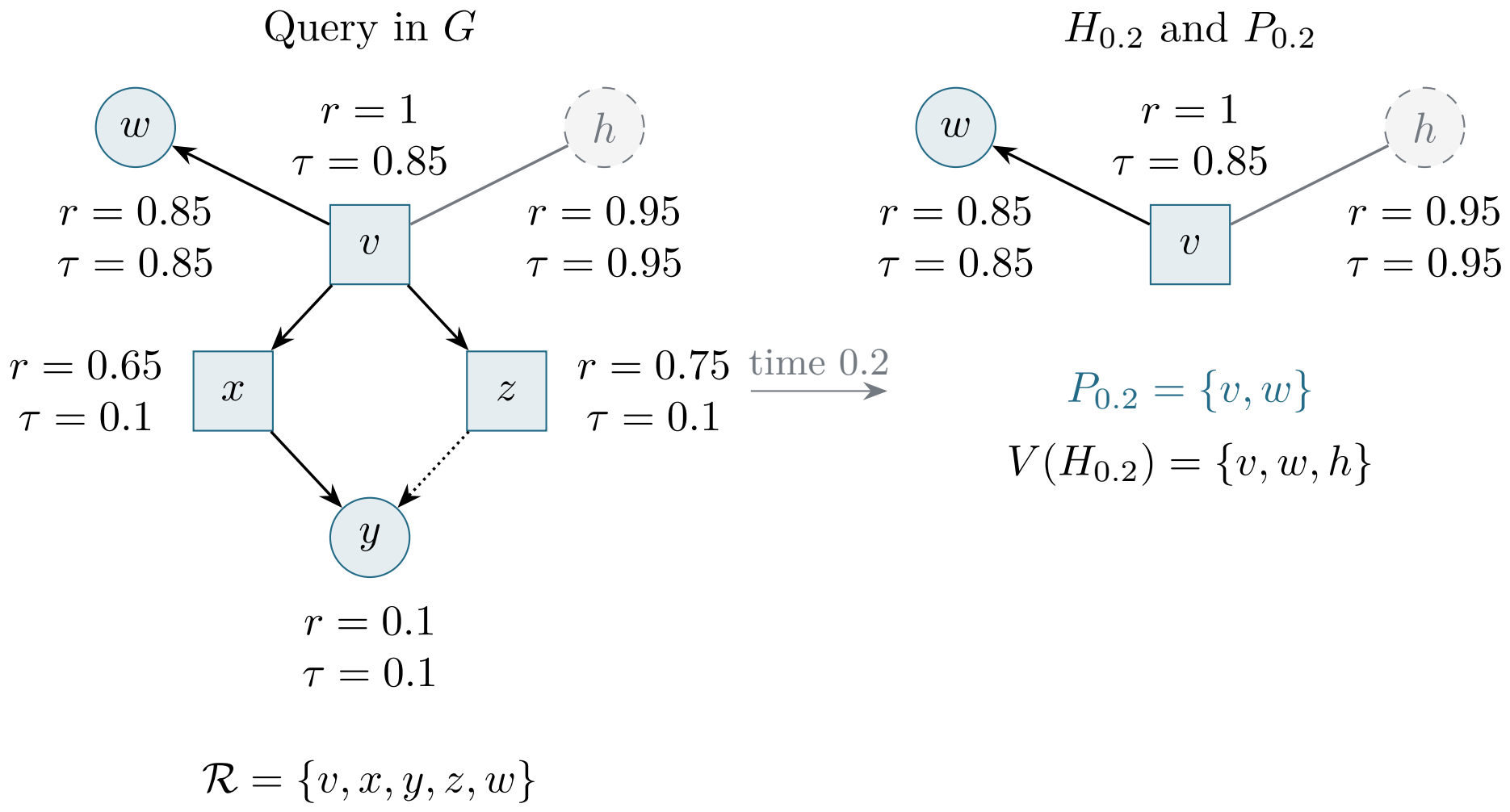

\paragraph{From elimination times to probe complexity.}
Write $\rv{U}\coloneqq|\rv{\cR}|$ and, for $s\ge1$, define
\[
 \rv{M}_s\coloneqq\sum_{u\in\rv{\cR}}\rv{\tau}(u)^s.
\]
The main novelty of our analysis lies in focusing on $\rv{M}_s$ instead of $\rv{U}$ directly. This sum gives less weight to vertices eliminated early. We first bound
an exponential moment of $\rv{M}_s$, independently of the graph size
and degree, for a suitable constant $s>1$.
Such a bound alone permits many evaluations with small elimination times.
Later, we use early stopping to show that
$\rv{U}$ is unlikely to exceed $O(\Delta^s\rv{M}_s)$ by much.
Together with the exponential-moment bound on $\rv{M}_s$, this yields
the exponential tail
$\Prb[\rv{U}>t\Delta^s]\le e^{-\Omega(t)}$ for sufficiently large $t$.
We keep $s$ as a parameter to explain the bounds that lead us to
choose $s=5$.
\FloatBarrier

\paragraph{Weighted sum over vertex sets in the residual graph.}
The evaluated set depends on the ranks, so we cannot treat its vertices
as a predetermined set with independent ranks.
For a time $a\in(0,1)$ and a deterministic nonnegative integrable
function $\psi:(a,1)\to[0,\infty)$, consider all sets
$S\subseteq V(\rv{H}_a)$ that contain $v$ and in which each nonroot
vertex has a higher-ranked neighbor in $S$. Define
\[
 \rv{\cZ}_a(\psi)
 \coloneqq\sum_S\prod_{u\in S\setminus\{v\}}\psi(\rv{r}(u)),
\]
where the sum is zero if $v\notin V(\rv{H}_a)$.
In Lemma~\ref{lem:partition}) we show that
\[
 \int_a^1\psi(r)\,d r\le a
 \quad\Longrightarrow\quad
 \E\rv{\cZ}_a(\psi)\le1.
\]
Since $\rv{M}_s$ can be written as a weighted integral of $|\rv{P}_a|$,
we will apply this lemma to $\rv{P}_a$. Whenever $\rv{P}_a$ is nonempty,
its product of weights is one of the terms in $\rv{\cZ}_a(\psi)$.
For a suitable choice of positive weights, taking logarithms turns this
product into a sum over vertices; integrating over $a$ then yields
inequalities involving $\rv{M}_s$.

\paragraph{Why the weighted sum has expectation at most one.}
A star centered at $v$ illustrates why summing over so many sets is
possible. If any leaf has rank at most $a$, then $v$ is eliminated
and $\rv{\cZ}_a(\psi)=0$. Otherwise, every subset of the leaves can be
included with $v$. On this event, each leaf $u$ contributes a factor
$1+\psi(\rv{r}(u))$, where $1$ accounts
for omitting $u$ and $\psi(\rv{r}(u))$ for including it.
With $d$ leaves and $b\coloneqq\int_a^1\psi(r)\,d r$, independence
therefore gives $\E\rv{\cZ}_a(\psi)=(1-a+b)^d\le1$.
The many possible sets are balanced by the probability that the root
has not been eliminated. The general lemma captures this balance even
when eliminations depend on overlapping neighborhoods.

For a general graph, the proof expresses $\E\rv{\cZ}_a(\psi)$ as a sum over pairs of lists
$(T,C)$. The list $T$ contains the vertices processed by time $a$ in
increasing rank order; $C$ contains the nonroot vertices of a set
counted in $\rv{\cZ}_a(\psi)$ in decreasing rank order.
The two lists are disjoint because vertices in $T$ have ranks at most $a$,
whereas vertices in $C$ belong to $\rv{H}_a$ and hence have ranks greater than $a$.
Conditional on $T$, the remaining nonroot ranks are independent uniform
on $(a,1)$. Symmetry of the product of weights under permutations of
these ranks makes each pair's contribution depend on $\psi$ only
through $b\coloneqq\int_a^1\psi(r)\,d r$.

Every interleaving of $T$ and $C$ uniquely determines both lists.
To recover them, scan the interleaving while growing a set from $v$.
A vertex still present and adjacent to the growing set is assigned to
$C$; every other vertex is assigned to $T$ and processed by greedy.
An accepted vertex of $T$ cannot be adjacent to $v$ or to a vertex of
$C$, since these vertices belong to the residual graph after $T$.
A rejected vertex of $T$ has already been eliminated, whereas a vertex
of $C$ is present and adjacent to $v$ or to an earlier vertex of $C$.
These facts make the split unambiguous.

Now sample each nonroot vertex independently with probability $a$
and order the sample uniformly. This split always produces a valid pair $(T,C)$.
Counting its interleavings shows that the probability of outputting
$(T,C)$ equals that pair's contribution to $\E\rv{\cZ}_a(\psi)$ when
$b=a$. The output probabilities sum to one; $b\le a$ can only decrease
the weighted sum. 

\paragraph{Applying the weighted sum lemma to \texorpdfstring{$\rv{P}_t$}{Pt}.}
We want to bound $\rv{M}_s$, whereas the weighted sum
lemma controls products of $\psi(\rv{r}(u))$. Each evaluated vertex $u$ belongs
to $\rv{P}_t$ exactly for $0\le t<\rv{\tau}(u)$.
Thus integrating the indicator $\mathbf{1}_{\{u\in\rv{P}_t\}}$
against $st^{s-1}\,d t$ gives
$\int_0^1 st^{s-1}\mathbf{1}_{\{u\in\rv{P}_t\}}\,d t=\rv{\tau}(u)^s$.
Summing over evaluated vertices other than the root $v$ gives
\[
 \rv{M}_s-\rv{\tau}(v)^s
 =\sum_{u\in\rv{\cR}\setminus\{v\}}\rv{\tau}(u)^s
 =s\int_0^1t^{s-1}|\rv{P}_t\setminus\{v\}|\,d t.
\]
For $s>1$, use the
weight function $w_t(r)\coloneqq(s-1)(t/r)^s$ for $r\in(t,1)$.
It satisfies $\int_t^1w_t(r)\,d r\le t$, so the weighted sum lemma gives
$\E\rv{\cZ}_t(w_t)\le1$.
The product on $\rv{P}_t\setminus\{v\}$ satisfies
\[
 \prod_{u\in\rv{P}_t\setminus\{v\}}w_t(\rv{r}(u))
 \le 1+\rv{\cZ}_t(w_t).
\]
If $\rv{P}_t$ is nonempty, the product on the left is one of the terms
in $\rv{\cZ}_t(w_t)$. If $\rv{P}_t$ is empty, the product equals $1$
and $v\notin V(\rv{H}_t)$, so $\rv{\cZ}_t(w_t)=0$; the added $1$
covers this case.
Taking logarithms of this inequality and integrating against
$st^{s-1}\,d t$ gives, with $c_s\coloneqq\ln(s-1)-1$,
\begin{equation}\label{eq:intro-one-cutoff}
 c_s(\rv{M}_s-\rv{\tau}(v)^s)\le s\rv{D}+\rv{L}_1,
\end{equation}
where
\[
 \rv{D}\coloneqq\sum_{u\in\rv{\cR}\setminus\{v\}}
       \rv{\tau}(u)^s\ln\frac{\rv{r}(u)}{\rv{\tau}(u)},
\]
and $\rv{L}_1$ is a weighted average of
$\ln(1+\rv{\cZ}_t(w_t))$ with density $st^{s-1}$.
The term $\rv{D}$ arises because each vertex contributes to the integral
only up to $t=\tau$, rather than up to $t=r$.
Accepted vertices contribute zero to $\rv{D}$.
By Jensen's inequality and $\E\rv{\cZ}_t(w_t)\le1$, we also have
$\E e^{\rv{L}_1}\le2$.
Even when $c_s>0$, \eqref{eq:intro-one-cutoff} does not bound $\rv{M}_s$ alone,
because $\rv{D}$ on the right remains uncontrolled.

\paragraph{Bounding \texorpdfstring{$\rv{D}$}{D} by adding evaluated vertices.}
To bound $\rv{D}$, we express each vertex's contribution as an integral
over two times. For any nonroot evaluated vertex $x$,
\begin{equation}\label{eq:intro-D-integral}
 \rv{\tau}(x)^s\ln\frac{\rv{r}(x)}{\rv{\tau}(x)}
 =s\int_0^{\rv{\tau}(x)}a^{s-1}\,d a
    \int_{\rv{\tau}(x)}^{\rv{r}(x)}\frac{d t}{t}.
\end{equation}
For each pair $0<a<t<1$, we therefore want to count nonroot evaluated
vertices satisfying $a<\rv{\tau}(x)\le t<\rv{r}(x)$. These vertices are
absent from $\rv{P}_t$ but belong to $\rv{H}_a$, so we apply the weighted sum
lemma in $\rv{H}_a$.

To include their contributions, we add subsets of these vertices to
$\rv{P}_t$. Early stopping and the increasing rank order of neighbor
evaluations ensure that each such vertex $x$ has a first caller with
elimination time at least $\rv{r}(x)>t$. Its first
caller therefore lies in $\rv{P}_t$ and has higher rank than $x$.
Consequently, every choice of added vertices gives a set counted in
$\rv{\cZ}_a(\psi)$ when $\rv{P}_t$ is nonempty. For example, in
Figure~\ref{fig:elimination-example} with $a=0.05$ and $t=0.2$, we may
add $x$, $z$, both, or neither to $P_t=\{v,w\}$, since their first
caller $v$ lies in $P_t$.

We use $\psi\coloneqq(a/t)w_t$ on $(t,1)$, extended by zero on $(a,t]$.
The factor $a/t$ makes its integral at most $a$, as required by the
weighted sum lemma. Summing over all subsets of added vertices gives
one factor $1+\psi(\rv{r}(x))$ per vertex, and hence
\[
 \left(\prod_{u\in\rv{P}_t\setminus\{v\}}\psi(\rv{r}(u))\right)
 \left(\prod_{\substack{x\in\rv{\cR}\setminus\{v\}\\
                       a<\rv{\tau}(x)\le t<\rv{r}(x)}}
       (1+\psi(\rv{r}(x)))\right)
 \le 1+\rv{\cZ}_a(\psi).
\]
If $\rv{P}_t$ is empty, there are no vertices to add; the extra $1$
on the right covers this case as before.

\paragraph{From the product bound to an inequality for \texorpdfstring{$\rv{D}$}{D}.}
Taking logarithms turns the added factors into a sum of positive
contributions $\ln(1+\psi(\rv{r}(x)))$. For this choice of $\psi$,
concavity of the logarithm then gives an upper bound on the weighted
count in which each added vertex $x$ contributes $(t/\rv{r}(x))^s$.
We integrate this bound over $a$ and $t$, choosing the integration
weights so that each vertex's accumulated contribution over
$a<\rv{\tau}(x)\le t<\rv{r}(x)$ equals its term
in~\eqref{eq:intro-D-integral}. Thus the added vertices yield $\rv{D}$.
The product over $\rv{P}_t$ contributes further terms involving
$\rv{M}_s$ and $\rv{D}$, as in the first application of the lemma.

Write $\rv{X}\coloneqq\rv{M}_s-\rv{\tau}(v)^s$ for the nonroot
contribution to $\rv{M}_s$. The time integrals give positive coefficients
$u_s,w_s$ depending only on $s$, and a weighted average $\rv{L}_2$
of $\ln(1+\rv{\cZ}_a(\psi))$.
Together with~\eqref{eq:intro-one-cutoff}, we obtain the two bounds
\[
\begin{aligned}
 c_s\rv{X}&\le s\rv{D}+\rv{L}_1,\\
 \rv{D}&\le u_s(\rv{L}_2+s\rv{D}-c_s\rv{X})+w_s\rv{X}.
\end{aligned}
\]
Since $\E\rv{\cZ}_a(\psi)\le1$,
Jensen's inequality gives $\E e^{\rv{L}_2}\le2$, just as for $\rv{L}_1$.

\paragraph{Eliminating \texorpdfstring{$\rv{D}$}{D} and choosing the exponent.}
If $0<su_s<1$, multiplying the second inequality by $s$ and using
the first to eliminate $\rv{D}$ gives
\[
 (c_s-sw_s)\rv{X}
 \le(1-su_s)\rv{L}_1+su_s\rv{L}_2.
\]
The right-hand side is a convex combination of $\rv{L}_1$ and
$\rv{L}_2$, so Jensen's inequality gives
$\E e^{(c_s-sw_s)\rv{X}}\le2$.
It remains to choose $s$ so that $0<su_s<1$ and $c_s-sw_s>0$.
Since $w_s>0$, positivity first requires $c_s=\ln(s-1)-1>0$,
or $s>1+e$. At $s=4$, subtracting $sw_s$ still leaves a negative
coefficient. The estimates in Appendix~\ref{sec:continuous-coefficients}
show that $s=5$ satisfies both conditions, with $c_5-5w_5\ge1/160$.
Thus $5$ is the first integer exponent for which this calculation
works; noninteger exponents satisfying the same conditions can also be used.
For $s=5$, we have $\rv{X}\ge0$ and
$\rv{M}_5-1\le\rv{X}$ because $\rv{\tau}(v)^5\le1$. Hence
\[
 \E\exp\left(\frac{\rv{M}_5-1}{160}\right)\le2
 \qquad\text{(Lemma~\ref{lem:weighted-count}).}
\]

\paragraph{Recovering the number of evaluated vertices.}
We now use the bound on $\rv{M}_5$ to bound the total number
$\rv{U}$ of evaluated vertices. The difficulty is that vertices with
small elimination times contribute little to $\rv{M}_5$.
We first relate $\rv{U}$ to $\Delta\rv{M}_1$, then express the resulting
bound in terms of $\rv{M}_s$.

Conditioning on the accepted vertices and their ranks allows us to
reveal the remaining ranks so that each nonroot rejected vertex's
conditional probability of being evaluated is bounded by the sum of
elimination times of evaluated neighbors whose status is already determined.
Summing these bounds counts each $\rv{\tau}(u)$ at most
$\deg_G(u)$ times, giving a total of at most
$\sum_{u\in\rv{\cR}}\deg_G(u)\rv{\tau}(u)\le\Delta\rv{M}_1$.
Each evaluated accepted vertex other than the root was first called by
a vertex that is rejected upon receiving its answer. Since the caller
then stops, it can first call at most one accepted vertex.
Thus bounding the number of evaluated rejected vertices bounds $\rv{U}$.
Conditional independence at each revelation step gives
\begin{equation}\label{eq:intro-evaluation-M1}
 \E\exp\left(\frac{\rv{U}-2}{2}-2\Delta\rv{M}_1\right)\le1.
\end{equation}

For any $s>1$, applying $y\le1+y^s$ with $y=8\Delta\rv{\tau}(u)$
and summing over evaluated vertices gives
$8\Delta\rv{M}_1\le\rv{U}+(8\Delta)^s\rv{M}_s$.
Substituting this into~\eqref{eq:intro-evaluation-M1} and collecting
the terms involving $\rv{U}$ gives
\[
 \E\exp\left(\frac{\rv{U}-(8\Delta)^s\rv{M}_s}{4}\right)\le e
 \qquad\text{(Lemma~\ref{lem:absorption}).}
\]
Combining this with the bound on $\rv{M}_5$ gives
$\Prb[\rv{U}>t\Delta^5]\le e^{-\Omega(t)}$ for sufficiently large $t$.
Scanning each evaluated vertex's
adjacency list contributes the last factor of $\Delta$, giving the
$O(\Delta^6)$ probe bound.

\subsubsection{Lower bound for arbitrary MIS}
\label{sec:lower-overview}

For an algorithm that may choose any MIS, we construct two distributions
$\mathcal D_0$ and $\mathcal D_1$ of randomly labeled graphs with a hidden
vertex set $A$, and query a uniformly chosen vertex of $A$.
Regardless of how the algorithm chooses an MIS, the probability that
the query vertex belongs to that MIS is larger under $\mathcal D_0$
than under $\mathcal D_1$ by at least a positive constant. On the other hand, we show that based on $o(\Delta^{1.5})$ adjacency list probes the algorithm can't differentiate between the source distributions $\mathcal D_0,\mathcal D_1$.

\paragraph{The number of vertices of $A$ in an MIS.}
Outside $A$, both constructions have cliques of size $\Theta(\Delta)$,
with only $O((\log\Delta)^2)$ edges per vertex leaving its clique.

In $\mathcal D_0$, $A$ is independent and is connected randomly to the
large cliques.
Since an MIS selects at most one vertex from each large clique,
maximality forces every vertex of $A$ with no neighbor among those
selections into the MIS. The difficulty is that the MIS can be chosen after
seeing all the random connections. For a selection of one vertex per
large clique made before those connections, the expected fraction
of vertices of $A$ with no selected neighbor is close to $e^{-1}$.
Concentration and a union bound strengthen this
to a statement simultaneous over \emph{every} selection of at most
one vertex per clique: at least $|A|/4$ vertices of $A$ have no selected
neighbor. For every sufficiently large $\Delta$, this holds with
probability tending to one as the graph size grows
(Lemma~\ref{lem:amis-lb-coverage}).

In $\mathcal D_1$, we partition $A$ into cliques of eight vertices
($K_8$), so independence limits the number selected from $A$ to $|A|/8$.
Consistency across queries requires that, almost surely over the shared
random tape, all answers describe the same MIS. Thus these bounds on the
number of vertices selected from $A$ imply that the probability that a
uniformly chosen vertex of $A$ belongs to
the chosen MIS is larger under $\mathcal D_0$ than under $\mathcal D_1$
by at least a positive constant.

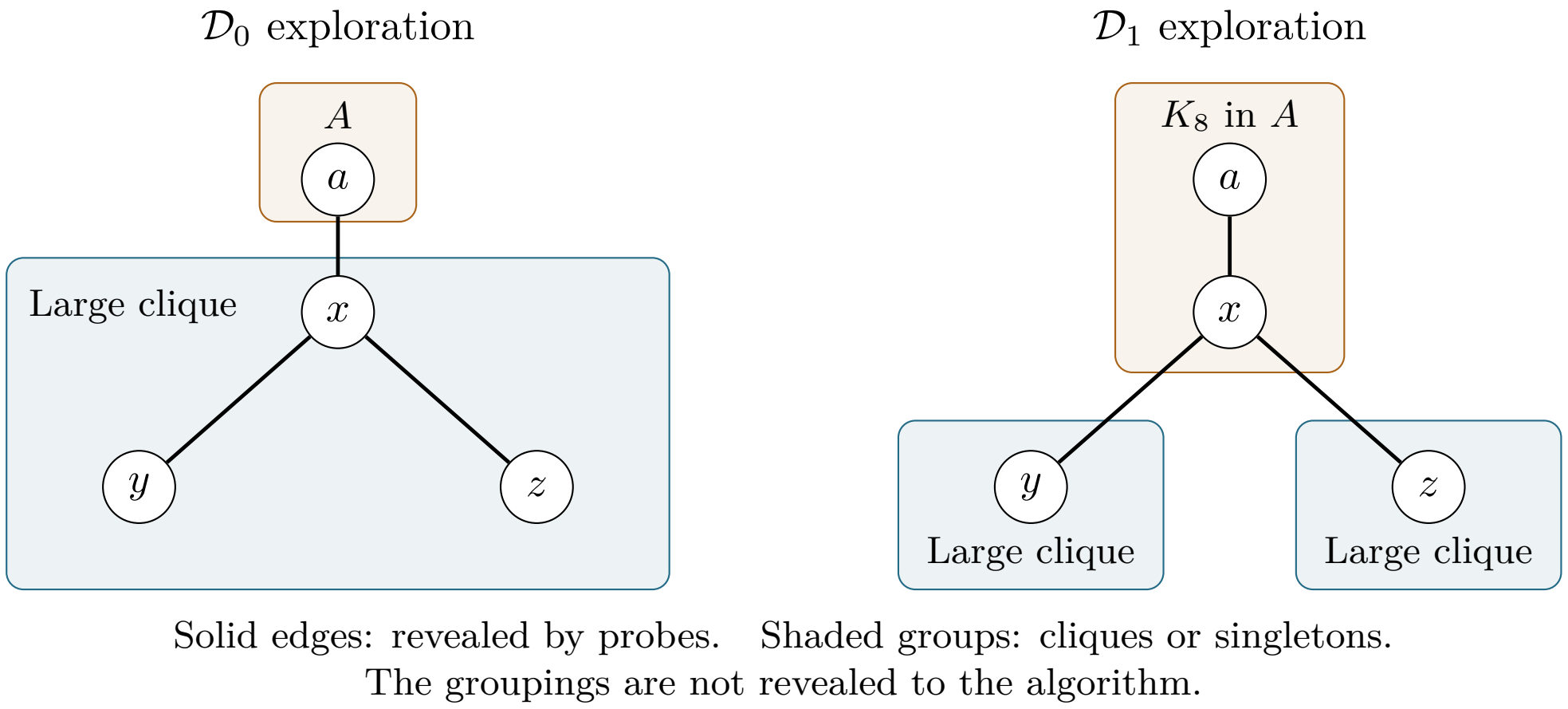
\begin{figure}[!htbp]
\centering
\begin{tikzpicture}[
  x=1cm,y=1cm,font=\small,
  vertex/.style={circle,draw=black,fill=white,minimum size=6mm,inner sep=1pt},
  a block/.style={draw=ubOrange,fill=ubOrange!8,rounded corners=4pt},
  b block/.style={draw=ubBlue,fill=ubBlue!8,rounded corners=4pt},
  revealed/.style={draw=black,line width=.9pt},
  note/.style={font=\footnotesize,align=center}
]
\foreach \shift/\side in {0/0,7.4/1} {
  \begin{scope}[xshift=\shift cm]
    \ifnum\side=0
      \node at (3.3,5.2) {$\mathcal D_0$ exploration};
      \path[a block] (2.65,3.6) rectangle (3.95,4.75);
      \node[note] at (3.3,4.48) {$A$};
      \path[b block] (.55,.55) rectangle (6.05,3.3);
      \node[note] at (1.6,2.9) {Large clique};
    \else
      \node at (3.3,5.2) {$\mathcal D_1$ exploration};
      \path[a block] (2.35,2.35) rectangle (4.25,4.75);
      \node[note] at (3.3,4.48) {$K_8$ in $A$};
      \path[b block] (.55,.55) rectangle (2.75,1.95);
      \path[b block] (3.85,.55) rectangle (6.05,1.95);
      \node[note] at (1.65,.85) {Large clique};
      \node[note] at (4.95,.85) {Large clique};
    \fi
    \node[vertex] (a\side) at (3.3,3.95) {$a$};
    \node[vertex] (x\side) at (3.3,2.85) {$x$};
    \node[vertex] (y\side) at (1.65,1.4) {$y$};
    \node[vertex] (z\side) at (4.95,1.4) {$z$};
    \draw[revealed] (a\side) -- (x\side);
    \draw[revealed] (x\side) -- (y\side);
    \draw[revealed] (x\side) -- (z\side);
  \end{scope}
}
\node[note] at (7,-.05)
  {Solid edges: revealed by probes.\quad Shaded groups: cliques or singletons.\\
   The groupings are not revealed to the algorithm.};
\end{tikzpicture}
\caption{The same revealed edges $ax,xy,xz$ in the two explorations.
In $\mathcal D_0$, $x,y,z$ lie in one large clique outside $A$;
in $\mathcal D_1$, $a,x$ lie in a $K_8$ inside $A$, and $y,z$ lie
in distinct large cliques outside $A$. Only representative vertices
and revealed edges are drawn. The shaded groupings are hidden from
the algorithm, and the replies, including the vertex labels, can agree.}
\label{fig:amis-lb-coupling}
\end{figure}

\paragraph{Probing an edge within $A$ need not distinguish $\mathcal D_0$ from $\mathcal D_1$.}
The extra $\sqrt\Delta$ factor in our lower bound comes from concealing
whether the returned neighbor belongs to $A$ or to a large clique,
even after an edge within $A$ has been probed.
To explain this, consider the two exploration processes used in the
proof. They generate replies on demand, keep the prescribed cliques,
and give every vertex degree $\Delta$ with a uniformly random list
order. In the $\mathcal D_1$ exploration, seven entries in each $A$
vertex's list lead to its $K_8$ neighbors. Probing one of these entries
can still return the same new label as an edge to a large clique in
the $\mathcal D_0$ exploration. For example, starting at a vertex of $A$ labeled $a$,
both processes can reveal $ax,xy,xz$, even though $x,y,z$ lie in one
large clique in $\mathcal D_0$, whereas $a,x$ lie in a $K_8$ and
$y,z$ lie in distinct large cliques in $\mathcal D_1$.
Figure~\ref{fig:amis-lb-coupling} shows this example. The oracle does
not reveal which clique contains a vertex.

The same idea matches a tree of revealed edges: new vertices in one
large clique in $\mathcal D_0$ receive the same labels as vertices
spread across several cliques in $\mathcal D_1$. An additional edge
between already seen vertices can expose differences in which vertices
belong to the same clique.
After $t\le\Delta/2$ probes specifying or returning vertices of this
large clique, at most $t$ of its vertices have been seen. A newly
exposed edge within the clique reaches an already seen vertex with
probability $O(t/\Delta)$, giving probability at most $O(t^2/\Delta)$
of such a discrepancy within $t$ probes. As in the birthday paradox,
this identifies $\sqrt\Delta$ as the relevant scale. Combined with
the $7/\Delta$ fraction of list positions occupied by $K_8$ edges,
it suggests the scale $\Delta\sqrt\Delta=\Delta^{3/2}$.
Making this intuition valid for adaptive exploration is the remaining
challenge.
\FloatBarrier

\paragraph{Controlling adaptive exploration with independent marks.}
An adaptive algorithm may concentrate its probes on a few cliques,
so the rarity of the $K_8$ edges alone does not justify multiplying
$\Delta$ by $\sqrt\Delta$. Fix the algorithm's shared tape. At each
vertex of $A$ in the $\mathcal D_0$ exploration, independently mark
seven uniformly chosen distinct adjacency list positions. Generate
the entire $\mathcal D_0$ execution without using these marks, so the
marks are independent of where the algorithm spends its probes.

We use the marks to couple the $\mathcal D_1$ exploration to the
$\mathcal D_0$ exploration. Whenever equally labeled vertices in the
two explorations both lie in $A$, place the seven $K_8$ edges of the
$\mathcal D_1$ vertex at the marked positions of the $\mathcal D_0$
vertex. Probing a previously unexposed marked position then reaches
a new large clique in $\mathcal D_0$ and a new vertex of the same
$K_8$ in $\mathcal D_1$; we give the returned vertices the same label.

Even after conditioning on the \emph{entire} $\mathcal D_0$ execution,
each large clique first reached from $A$ has probability $7/\Delta$
of having been entered through a marked position. The number of probes
that specify or return vertices of that clique is already determined
by the execution. Since each probe specifies or returns vertices in at
most two cliques, the expected total over cliques entered through marked
positions is at most $14q/\Delta$ for any procedure using at most
$q$ probes. This bound includes all later exploration of those
cliques, however adaptively the algorithm chose to spend its probes.

By Markov's inequality, reaching $\lfloor\sqrt\Delta\rfloor$ probes
in any clique entered through a marked position has probability
$O(q/\Delta^{3/2})$. Before that threshold, each probe
in one of these cliques has probability $O(1/\sqrt\Delta)$ of
exposing differences in which vertices belong to the same clique, so
the expected total number of such probes gives the same bound. We couple
the replies until the threshold is reached or a discrepancy occurs.
The probability that the coupling stops for either reason is
$O(q/\Delta^{3/2})$; sparse edges leaving large cliques and further
$K_8$ edges contribute smaller terms.

For fixed $\Delta$ and $q$, the replies generated by these exploration
processes approximate those obtained on graphs sampled from $\mathcal D_0$
and $\mathcal D_1$, with an error tending to zero as the graph size grows.
Thus any procedure using at most $q$ probes has probabilities of
answering that the query vertex belongs to the MIS under
$\mathcal D_0$ and $\mathcal D_1$ differing by at most
$O(q/\Delta^{3/2})+o(1)$ (Lemma~\ref{lem:amis-lb-coupling}).
Since zero-error correctness requires a positive constant difference
in these probabilities, the comparison yields an
$\Omega(\Delta^{3/2})$ probe lower bound with constant probability
under $\mathcal D_0$.
For some input graph, adjacency list orders, and query vertex, all
chosen independently of the shared tape, the LCA uses
$\Omega(\Delta^{3/2})$ probes with constant probability over that tape.

\subsection{Organization}

Section~\ref{sec:preliminaries} defines the oracle model and the recursive
algorithm. Section~\ref{sec:upper-bound} proves the upper bound for randomized
greedy MIS (Theorem~\ref{thm:main}), and Section~\ref{sec:amis-lb} proves
the lower bound for arbitrary MIS (Theorem~\ref{thm:arbitrary-mis-lower}).
Appendix~\ref{sec:continuous-coefficients} verifies the coefficient bounds
used in the upper-bound proof.

\section{Preliminaries}\label{sec:preliminaries}

We define the common adjacency-list oracle model and the consistency
requirement for LCAs that may choose any MIS. We also describe the greedy
process and the recursive procedure used for the upper bound.

Bold symbols denote random variables and other random objects.
Realizations, deterministic functions, and constants use ordinary type.
Deterministic functions retain ordinary type when evaluated at random arguments.
Sigma-algebras and operators also use ordinary type.
We write $\rv{r}$ for the shared random tape and $r$ for a realization.

Let $G=(V,E)$ be a finite simple undirected graph of maximum degree at
most an integer $\Delta\ge2$, and put $n\coloneqq|V|$. Vertices have labels in
$[n]$. The values $n$ and $\Delta$ are available to the algorithm without
probes. Write $N_G(u)$ for the neighbors of $u$ and
$N_G(S)\coloneqq\bigcup_{u\in S}N_G(u)$ for their union over a vertex set $S$.
For randomized greedy, the tape is the rank assignment
$\rv{r}=(\rv{r}(u))_{u\in V}$, whose entries are independent and uniform
in $(0,1)$. The ranks are distinct with probability one, and all
probabilistic arguments take place on this event. To define the algorithm
for every assignment, break ties by vertex labels. Given $r$, the greedy
algorithm processes vertices in
increasing rank order, accepting a vertex if it has no previously
accepted neighbor; its output is denoted $I_G(r)$, or simply $I(r)$ when
the graph is fixed.
We regard each vertex's rank $r(u)$ as its processing time in this greedy
algorithm. Thus, by time $t\in[0,1]$, all vertices with rank at most $t$ have
been processed.

\paragraph{Oracle access.}
The graph is accessed through degree probes, which return $\deg_G(u)$,
and neighbor probes, which return only the label of the $i$th
neighbor of $u$, or a null symbol if the index is out of range. The oracle
provides neither adjacency probes for specified vertex pairs nor probes
for the position of a specified neighbor in an adjacency list.
Each oracle call costs one probe.
Adjacency lists have arbitrary orders, independent of the shared
randomness. The algorithm may probe arbitrary vertex labels and choose
its probes adaptively; it may read individual entries without retrieving
a complete list. Local computation and
access to shared randomness are free.
For the upper bound, we assume access to shared independent uniform ranks
in $(0,1)$; we do not address seed length or finite-precision implementation.

\paragraph{Zero-error stateless MIS LCAs.}
A stateless MIS LCA $\mathcal A$ uses an input-independent shared random
tape $\rv{r}$ and retains no state between vertex queries. In particular,
each query starts with no graph information or cache from earlier queries,
although information may be cached within a query.
The tape is not restricted to a rank assignment, and the algorithm may
inspect the entire tape for free.
Zero-error correctness requires that, for every finite simple graph $G$
of maximum degree at most $\Delta$ and every adjacency-list ordering,
almost surely over $\rv{r}$, all vertex queries terminate and
their answers are the membership indicators of one MIS, denoted
$I_{\mathcal A}(G,\rv{r})$. This set need not be the greedy MIS.
Write $Q_{\mathcal A}(G,v;r)$ for the number of probes used on
a query at $v$. The set and the number of probes may depend on the list orders,
which we suppress from their arguments.

\paragraph{LCA implementation of randomized greedy MIS.}
For the upper bound, we use the following LCA implementation of randomized
greedy MIS, with caching and early stopping.
Fix $v\in V$. To decide whether $v$ belongs to $I(r)$,
the recursive algorithm returns a cached answer when available. Otherwise
it recursively evaluates its lower-ranked neighbors in increasing rank
order. It uses \emph{early stopping}: as soon as a neighbor is found to
belong to $I(r)$, it rejects $v$ and skips recursive evaluation of the
remaining neighbors. If no lower-ranked neighbor belongs to $I(r)$, it
accepts $v$. It caches the resulting membership bit. Each top-level query
starts with an empty cache. On the distinct-rank event, ranks strictly
decrease along recursive calls. Thus a vertex cannot be evaluated again
before its first evaluation finishes, and every repeated call returns a
cached answer. Induction on rank shows that the returned bit correctly
indicates whether $v\in I(r)$.

Write $\cR\coloneqq\cR_G(v,r)\subseteq V$ for the set of distinct evaluated vertices, and
\begin{equation}\label{eq:evaluations}
 U_G(v,r)\coloneqq|\cR|.
\end{equation}
For the upper bound, on first evaluating a vertex, retrieve its degree and all
entries of its adjacency list, and then order the lower-ranked neighbors
by rank. Write $Q_G(v,r)$ for the number of probes used by this algorithm:
\begin{equation}\label{eq:probe-cost}
 Q_G(v,r)
 =\sum_{u\in\cR}(1+\deg_G(u))\le(\Delta+1)U_G(v,r).
\end{equation}
Retrieving complete lists is a choice of this implementation, not a
requirement of the oracle model.
Under the random rank assignment, write $\rv{\cR}\coloneqq\cR_G(v,\rv{r})$.
The number of evaluated vertices and the number of probes are
$U_G(v,\rv{r})$ and $Q_G(v,\rv{r})$, respectively.

\section{An Exponential Tail Bound for Randomized Greedy MIS}\label{sec:upper-bound}

Let $G=(V,E)$ be a graph of maximum degree at most $\Delta$, and let
$v\in V$. We use the recursive procedure from
Section~\ref{sec:preliminaries}. Recall that
$\rv{\cR}=\cR_G(v,\rv{r})$ is the set of distinct evaluated vertices,
including $v$; these vertices may be accepted or rejected.

We bound the number $Q_G(v,\rv{r})$ of probes defined in
Section~\ref{sec:preliminaries}. The proof first bounds the
number $|\rv{\cR}|$ of evaluated vertices and then uses~\eqref{eq:probe-cost}
to obtain the probe bound.
The resulting tail bound implies the MIS LCA guarantee in
Theorem~\ref{thm:main}.

\begin{theorem}[Tail bound for recursive randomized greedy MIS]\label{thm:rgmis}
There is an absolute constant $C$ such that, for every such graph $G$,
every vertex $v\in V(G)$, and every $\lambda\ge0$,
\[
 \Prb_{\rv{r}}\{Q_G(v,\rv{r})>C\Delta^6(1+\lambda)\}\le e^{-\lambda}.
\]
\end{theorem}

\begin{proof}[Proof of Theorem~\ref{thm:main} from Theorem~\ref{thm:rgmis}]
Use one shared rank assignment and answer each query by the recursive
algorithm with a fresh cache. By the correctness of recursive evaluation,
all answers agree with the greedy MIS $I(\rv{r})$.
Integrating the tail in Theorem~\ref{thm:rgmis} gives an $O(\Delta^6)$
bound on the expected number of probes at every query vertex. Taking
$\lambda=\ln(n/\delta)$ and a union bound over the $n$ vertices gives the
simultaneous bound. 
\end{proof}

\subsection{Elimination times and proof outline}\label{sec:upper-outline}

Increasing only the query root's rank cannot remove an evaluation:
computations initiated below its old rank have identical answers and cache
contents, and additional evaluations can only follow these computations.
For the rest of the upper-bound proof, we therefore set $\rv{r}(v)=1$
and keep independent uniform ranks elsewhere; the actual algorithm uses
the original ranks.

For each nonroot evaluated vertex $u$, let $\rv{p}(u)$ be its first caller, called
its parent. These parent edges form a rooted tree on the evaluated vertices,
with root $v$.

Equivalently, we may run the greedy algorithm by repeatedly accepting the
minimum-ranked remaining vertex and immediately eliminating it and all its
remaining neighbors. Those neighbors are already blocked from the independent
set, so skipping their later visits does not change $I(\rv{r})$.
Define the \emph{elimination time} $\rv{\tau}(u)$ of each $u\in V$ as $\rv{r}(u)$ if
$u\in I(\rv{r})$, and otherwise as the rank of its earliest accepted neighbor.
Elimination times use the same time scale as ranks, but a rejected vertex
is eliminated before its own processing time $\rv{r}(u)$.
Every call $u\to w$ satisfies
\begin{equation}\label{eq:edge}
 \rv{\tau}(w)\le \rv{r}(w)\le\rv{\tau}(u),\qquad \rv{r}(w)<\rv{r}(u).
\end{equation}
The inequality $\rv{r}(w)\le\rv{\tau}(u)$ follows from early stopping and the increasing rank order of neighbor evaluations.
For $0\le a<1$, let $\rv{H}_a\coloneqq G[\{u\in V:\rv{\tau}(u)>a\}]$ be the residual graph after
all eliminations up to time $a$.
The greedy elimination process determines $\rv{H}_a$, whereas the
query's recursive computation determines which vertices are evaluated.
For $0\le t<1$, write
\[
 \rv{P}_t\coloneqq\rv{\cR}\cap V(\rv{H}_t)
\]
for the evaluated vertices in $\rv{H}_t$. By \eqref{eq:edge}, if a vertex
belongs to $\rv{P}_t$, all its ancestors in the parent tree also belong
to $\rv{P}_t$.
Thus every nonempty $\rv{P}_t$ contains $v$, and each nonroot vertex has
a higher-ranked neighbor in $\rv{P}_t$.

Figure~\ref{fig:elimination-example} illustrates these distinctions:
$x,z$ are evaluated but eliminated before their own ranks, whereas
$h\in V(H_{0.2})$ is not evaluated.

\paragraph{Two exponential-moment bounds.}
Write $\rv{U}\coloneqq|\rv{\cR}|$. For any $s\ge1$, let $\rv{M}_s$ be the sum
of the $s$-th powers of the elimination times over all evaluated vertices:
\[
 \rv{M}_s\coloneqq\sum_{u\in\rv{\cR}}\rv{\tau}(u)^s.
\]
The root's contribution $\rv{\tau}(v)^s$ is at most one, even though
its rank is one: an earlier accepted neighbor may eliminate it.
Thus $\rv{M}_s-1$ is at most the sum over nonroot evaluated vertices.
The first lemma bounds an exponential moment of $\rv{M}_5-1$.
Its proof keeps the exponent $s$ as a parameter and takes $s=5$
when checking the resulting coefficient
conditions.

\begin{lemma}[An exponential-moment bound for $\rv{M}_5$]\label{lem:weighted-count}
With $\rv{r}(v)=1$ and independent uniform ranks elsewhere, the
following bound holds for $\kappa=1/160$:
\begin{equation}\label{eq:M-mgf}
 \E e^{\kappa(\rv{M}_5-1)}\le2.
\end{equation}
\end{lemma}

A small value of $\rv{M}_s$ alone would still permit many evaluations with very
early elimination times. The next lemma bounds an exponential moment of
$\rv{U}-(8\Delta)^s\rv{M}_s$, controlling how much the total number of
evaluated vertices $\rv{U}$ can exceed $(8\Delta)^s\rv{M}_s$.

\begin{lemma}[From $\rv{M}_s$ to the number of evaluated vertices]\label{lem:absorption}
With $\rv{r}(v)=1$ and independent uniform ranks elsewhere, for every $s>1$,
\begin{equation}\label{eq:absorption}
 \E\exp\left(\frac{\rv{U}-(8\Delta)^s\rv{M}_s}{4}\right)\le e.
\end{equation}
\end{lemma}

We prove Lemma~\ref{lem:absorption} first, in
Section~\ref{sec:absorption}, to explain how elimination times control the
total number of evaluated vertices $\rv{U}$. We then prove Lemma~\ref{lem:weighted-count} in
Section~\ref{sec:weighted-count}. The two lemmas imply the theorem as follows.

\begin{proof}[Proof of Theorem~\ref{thm:rgmis} from the two lemmas]
More generally, fix constants $s>1$ and $\kappa>0$ such that
$\E e^{\kappa(\rv{M}_s-1)}\le2$ when the root rank is one.
Applying Markov's inequality to this exponential-moment bound and
\eqref{eq:absorption} shows that each of the following inequalities
fails with probability at most $e^{-\lambda}/2$. Hence, by a union
bound, with probability at least $1-e^{-\lambda}$, both
\[
 \rv{M}_s\le1+\frac{\lambda+\ln4}{\kappa},
 \qquad
 \rv{U}\le(8\Delta)^s\rv{M}_s+4(1+\lambda+\ln2)
\]
hold. Hence $\rv{U}=O(\Delta^s(1+\lambda))$. Increasing the root's rank to one
cannot decrease the number of evaluated vertices, so this bound also holds for the
original random rank of the root. Equation~\eqref{eq:probe-cost} therefore
gives a constant $C_{s,\kappa}$ such that
\begin{equation}\label{eq:weighted-probe-tail}
 \Prb\{Q_G(v,\rv{r})>
 C_{s,\kappa}\Delta^{1+s}(1+\lambda)\}\le e^{-\lambda}.
\end{equation}
Taking $s=5$ and $\kappa$ from Lemma~\ref{lem:weighted-count} proves
the theorem, since $1+s=6$.
\end{proof}

\subsection{From \texorpdfstring{$\rv{M}_s$}{Ms} to the number of evaluated vertices}\label{sec:absorption}

Our goal is to relate the total number $\rv{U}$ of evaluated vertices
to $\rv{M}_s$. We first prove an exponential-moment bound
(Lemma~\ref{lem:evaluation-M1}) that relates $\rv{U}$ to
$\Delta\rv{M}_1$. The inequality $y\le1+y^s$ then bounds
$\Delta\rv{M}_1$ by a fraction of $\rv{U}$ plus a multiple of
$\rv{M}_s$, yielding Lemma~\ref{lem:absorption}.
For the first step, we charge evaluated accepted vertices other than
the root to rejected vertices that called them, and bound the number
of evaluated rejected vertices using conditional evaluation probabilities.

We first show that the ranks in a residual graph suffice to determine
which of its vertices are evaluated.

\begin{lemma}[Evaluations in a residual graph]\label{lem:residual-query}
For $0\le t<1$, querying $v$ in $\rv{H}_t$ evaluates exactly the vertices
of the original evaluation that remain in $\rv{H}_t$:
\begin{equation}\label{eq:residual-query}
 \cR_G(v,\rv{r})\cap V(\rv{H}_t)=\cR_{\rv{H}_t}(v,\rv{r}|_{V(\rv{H}_t)}),
\end{equation}
with the evaluated set interpreted as empty when the root is absent.
\end{lemma}

\begin{proof}
A deleted neighbor of a vertex in $\rv{H}_t$ is rejected; otherwise its acceptance
would also delete that vertex. A recursive call from a vertex in $\rv{H}_t$ to
such a neighbor therefore returns false. By \eqref{eq:edge}, all further
recursive calls made from that neighbor stay outside $\rv{H}_t$.
Omitting calls to these deleted neighbors preserves all calls within
$\rv{H}_t$, their order, and their cache contents.
\end{proof}

Let
\[
 \rv{W}\coloneqq\rv{\cR}\setminus(I(\rv{r})\cup\{v\})
\]
be the set of evaluated rejected vertices other than the root.
Every evaluated accepted vertex other than the root has a rejected
first caller in $\rv{W}\cup\{v\}$. Each rejected vertex calls at most
one accepted vertex, since it then stops. Thus there are at most
$|\rv{W}|+1$ accepted nonroot vertices, giving
\begin{equation}\label{eq:deterministic-charge}
 \rv{U}\le2+2|\rv{W}|.
\end{equation}

To bound $|\rv{W}|$, we reveal the ranks of rejected vertices in
decreasing order of elimination time and bound their conditional
evaluation probabilities at each stage.
For a rank assignment $r$, list all vertices of $I(r)$ as
$z_1,\ldots,z_k$ in increasing rank order, including those outside
$\cR_G(v,r)$, and define the sequence
\[
 h(r)\coloneqq((z_1,r(z_1)),\ldots,(z_k,r(z_k))).
\]
We first reveal $\rv{h}\coloneqq h(\rv{r})$ and condition on its value.
The sequence $\rv{h}$ determines $I(\rv{r})$ and all elimination
times: an accepted vertex is eliminated at its own rank, and a rejected
vertex is eliminated at the rank of its earliest accepted neighbor.

For each distinct elimination time $t$ of a nonroot rejected vertex,
put
\[
 \rv{D}_t\coloneqq\{x\in V\setminus(I(\rv{r})\cup\{v\}):\rv{\tau}(x)=t\}.
\]
Thus $\rv{D}_t$ contains all nonroot rejected vertices eliminated by the
same accepted vertex, whether or not they are evaluated. The sequence $\rv{h}$
determines the sets $\rv{D}_t$ and their elimination times.
After conditioning on $\rv{h}$, list the times for which $\rv{D}_t$ is nonempty
as $t_1>\cdots>t_m$. At stage $i$, reveal the ranks of every
vertex in $\rv{D}_{t_i}$. Before this stage, the ranks of accepted vertices
and the root rank are known, as are the ranks of vertices in
$\rv{D}_{t_1},\ldots,\rv{D}_{t_{i-1}}$.

For $t=t_i$, let $\mathcal G_t$ be the sigma-algebra generated by
$\rv{h}$ and these previously revealed ranks of rejected vertices.

\begin{lemma}[Conditional evaluation probabilities]\label{lem:conditional-evaluation}
For $t=t_i$ and each $x\in\rv{D}_t$, define
\[
 \rv{m}_x\coloneqq\max\bigl(\{t\}\cup
             \{\rv{\tau}(u):u\in\rv{P}_t\cap N_G(x)\}\bigr),
 \qquad
 \rv{\pi}_x\coloneqq\frac{\rv{m}_x-t}{1-t}.
\]
The quantities $\rv{m}_x$ and $\rv{\pi}_x$ are
$\mathcal G_t$-measurable, and
\[
 x\in\rv{W}\quad\Longleftrightarrow\quad\rv{r}(x)\le\rv{m}_x.
\]
Conditional on $\mathcal G_t$, the indicators
$\mathbf1_{\{x\in\rv{W}\}}$, $x\in\rv{D}_t$, are independent
Bernoulli variables with means $\rv{\pi}_x$.
\end{lemma}

\begin{proof}
Conditional on $\rv{h}$, the ranks of nonroot rejected vertices remain
independent uniform on $(\rv{\tau}(x),1)$. The sequence $\rv{h}$ imposes precisely
the separate restrictions $\rv{r}(x)>\rv{\tau}(x)$.
Conversely, these restrictions reproduce $\rv{h}$, since every
remaining rejected vertex has rank above its own elimination time,
which is at least the current accepted vertex's rank. Later accepted vertices have larger
ranks, and the root has rank one.

Every vertex in $\rv{H}_t$ is either accepted or is a rejected vertex
whose elimination time is greater than $t$. Hence all ranks in
$\rv{H}_t$ are known before stage $i$, and
Lemma~\ref{lem:residual-query} makes $\rv{P}_t$
$\mathcal G_t$-measurable. Thus $\rv{m}_x$ and $\rv{\pi}_x$ are also
$\mathcal G_t$-measurable.

If $x$ is evaluated, its first caller $u$ has elimination time
$\rv{\tau}(u)\ge\rv{r}(x)>t$ by~\eqref{eq:edge}.
Thus $u\in\rv{P}_t\cap N_G(x)$, so $\rv{r}(x)\le\rv{m}_x$.
Conversely, $\rv{r}(x)\le\rv{m}_x$ and $\rv{r}(x)>t$ give an evaluated
neighbor $u\in\rv{P}_t$ with $\rv{r}(x)\le\rv{\tau}(u)\le\rv{r}(u)$.
Since ranks are distinct, $u$ considers $x$ before stopping, possibly
reusing the cached answer for $x$.

The ranks in $\rv{D}_t$ have not yet been revealed and remain independent
uniform on $(t,1)$ conditional on $\mathcal G_t$.
The equivalence just proved therefore gives the asserted conditional
independence and means.
\end{proof}

We now combine the conditional evaluation probabilities over all stages
to relate $\rv{U}$ to $\Delta\rv{M}_1$.

\begin{lemma}[An exponential-moment bound using $\rv{M}_1$]\label{lem:evaluation-M1}
With $\rv{r}(v)=1$ and independent uniform ranks elsewhere,
\begin{equation}\label{eq:direct-charge-mgf}
 \E\exp\left(\frac{\rv{U}-2}{2}-2\Delta\rv{M}_1\right)\le1.
\end{equation}
\end{lemma}

\begin{proof}
For a Bernoulli variable $\rv{B}$ of mean $\pi$,
$\E e^{\rv{B}}=1+(e-1)\pi\le e^{(e-1)\pi}$. Applying this to the
conditionally independent indicators in
Lemma~\ref{lem:conditional-evaluation}, for $t=t_i$, gives
\[
\begin{aligned}
 \E\!\left[e^{|\rv{W}\cap\rv{D}_t|}\,\middle|\,\mathcal G_t\right]
 =\prod_{x\in\rv{D}_t}
   \E\!\left[e^{\mathbf1_{\{x\in\rv{W}\}}}\,\middle|\,\mathcal G_t\right]
 =\prod_{x\in\rv{D}_t}\bigl(1+(e-1)\rv{\pi}_x\bigr)
 \le\exp\!\left((e-1)\sum_{x\in\rv{D}_t}\rv{\pi}_x\right).
\end{aligned}
\]
Since $\rv{D}_t$ and the probabilities $\rv{\pi}_x$ are
$\mathcal G_t$-measurable, we can multiply both sides by
$\exp(-(e-1)\sum_{x\in\rv{D}_t}\rv{\pi}_x)$ and bring this factor
inside the conditional expectation to obtain
\[
 \E\!\left[
   \exp\left(|\rv{W}\cap\rv{D}_t|-(e-1)\sum_{x\in\rv{D}_t}\rv{\pi}_x\right)
      \,\middle|\,\mathcal G_t\right]\le1.
\]
To combine all stages, write
\[
 \rv{F}_i\coloneqq
 \exp\left(|\rv{W}\cap\rv{D}_{t_i}|
       -(e-1)\sum_{x\in\rv{D}_{t_i}}\rv{\pi}_x\right),
 \qquad 1\le i\le m.
\]
The preceding bound states that
$\E[\rv{F}_i\mid\mathcal G_{t_i}]\le1$.
For $j<i$, both $\rv{W}\cap\rv{D}_{t_j}$ and the probabilities
$\rv{\pi}_x$ for $x\in\rv{D}_{t_j}$ are determined before stage $i$.
Thus $\prod_{j=1}^{i-1}\rv{F}_j$ is $\mathcal G_{t_i}$-measurable,
and the tower property gives
\[
\begin{aligned}
 \E\!\left[\prod_{j=1}^{i}\rv{F}_j\,\middle|\,\rv{h}\right]
 =\E\!\left[
    \left(\prod_{j=1}^{i-1}\rv{F}_j\right)
    \E[\rv{F}_i\mid\mathcal G_{t_i}]
    \,\middle|\,\rv{h}\right]
\le\E\!\left[\prod_{j=1}^{i-1}\rv{F}_j\,\middle|\,\rv{h}\right].
\end{aligned}
\]
Applying this inequality for $i=m,m-1,\ldots,1$ yields
$\E[\prod_{i=1}^m\rv{F}_i\mid\rv{h}]\le1$, with the empty product
equal to one. The sets $\rv{D}_{t_1},\ldots,\rv{D}_{t_m}$ partition
all nonroot rejected vertices, so
$\sum_{i=1}^m|\rv{W}\cap\rv{D}_{t_i}|=|\rv{W}|$ and the sums of
$\rv{\pi}_x$ together include every nonroot rejected vertex once.
Expanding the product and averaging over $\rv{h}$ therefore gives
\[
 \E e^{|\rv{W}|-(e-1)\rv{\Psi}}\le1,\qquad
 \rv{\Psi}\coloneqq\sum_{x\in V\setminus(I(\rv{r})\cup\{v\})}\rv{\pi}_x.
\]
Since $(b-t)/(1-t)\le b$ for $0\le t<1$ and $t\le b\le1$, and
$\rv{\pi}_x=0$ when $\rv{P}_t\cap N_G(x)$ is empty,
\[
 \rv{\pi}_x\le\sum_{u\in\rv{P}_t\cap N_G(x)}\rv{\tau}(u)
 \qquad(x\in\rv{D}_t).
\]
Summing over all nonroot rejected vertices charges each evaluated vertex
at most once per neighbor, so
\[
 \rv{\Psi}\le\sum_{u\in\rv{\cR}}\deg_G(u)\rv{\tau}(u)
 \le\Delta\rv{M}_1.
\]
Using~\eqref{eq:deterministic-charge} and $e-1<2$, we obtain
\eqref{eq:direct-charge-mgf}.
\end{proof}

\begin{proof}[Proof of Lemma~\ref{lem:absorption}]
For $s>1$, the inequality $y\le1+y^s$ holds for all $y\ge0$.
Apply it with $y=8\Delta\rv{\tau}(u)$ and sum over $u\in\rv{\cR}$ to get
\[
 8\Delta\rv{M}_1\le\rv{U}+(8\Delta)^s\rv{M}_s.
\]
Consequently,
\[
 \frac{\rv{U}-2}{2}-2\Delta\rv{M}_1
 \ge\frac{\rv{U}-(8\Delta)^s\rv{M}_s}{4}-1.
\]
Combining this inequality with Lemma~\ref{lem:evaluation-M1} proves
\eqref{eq:absorption}.
\end{proof}

\subsection{An exponential moment for \texorpdfstring{$\rv{M}_s$}{Ms}}\label{sec:weighted-count}

We prove Lemma~\ref{lem:weighted-count} while keeping the exponent $s>1$
as a parameter. There are two difficulties. First, the evaluated set
$\rv{\cR}$ depends on the ranks, so its vertices cannot be treated as
a predetermined set with independent ranks. For each time $a\in(0,1)$,
Lemma~\ref{lem:partition} bounds the expectation of a weighted sum over
vertex sets of $\rv{H}_a$. The sum ranges over all sets that contain $v$ and in
which each nonroot vertex has a higher-ranked neighbor within the set.
The lemma also gives an inequality that holds simultaneously for every
such set. We can therefore apply this inequality to the evaluated
vertices remaining in $\rv{H}_t$, namely $\rv{P}_t$, after the ranks
have been sampled.

Second, the lemma assigns weights according to \emph{ranks}, whereas
our target $\rv{M}_s$ uses \emph{elimination times}.
Integrating an inequality over the time $t$ that defines $\rv{H}_t$
gives an inequality involving $\rv{M}_s$.
It also involves the sum of $\rv{\tau}(u)^s\ln(\rv{r}(u)/\rv{\tau}(u))$
over all nonroot evaluated vertices $u$.
We also count nonroot evaluated vertices $u$ at times $t$ satisfying
$\rv{\tau}(u)\le t<\rv{r}(u)$ by considering $\rv{H}_a$ with
$a<\rv{\tau}(u)$. This gives a bound on the sum of logarithmic terms.
Combining the two inequalities eliminates this sum and leaves an
exponential-moment bound for $\rv{M}_s$. Only then do we choose $s=5$
to make the remaining coefficients positive.

\subsubsection{A weighted sum over vertex sets}\label{sec:evaluation-set-sum}

By \eqref{eq:edge}, if an evaluated vertex belongs to $\rv{H}_a$,
all its ancestors in the tree formed by the parent edges also belong
to $\rv{H}_a$. Thus each nonroot vertex of
$\rv{P}_a=\rv{\cR}\cap V(\rv{H}_a)$ has a neighbor of larger rank
in $\rv{P}_a$.
We use this property to specify the sets included in the weighted sum
$\rv{\cZ}_a(\psi)$ defined below.

Fix $0<a<1$. For a set $S\subseteq V(\rv{H}_a)$ containing $v$,
write $\Adm(S,\rv{r})$ for the condition that every vertex of
$S\setminus\{v\}$ has a higher-ranked neighbor in $S$.
For a deterministic nonnegative integrable weight
$\psi:(a,1)\to[0,\infty)$, define
\[
 \rv{\omega}_\psi(S)\coloneqq\prod_{u\in S\setminus\{v\}}\psi(\rv{r}(u)),\qquad
 \rv{\cZ}_a(\psi)\coloneqq\sum_{\substack{S\subseteq V(\rv{H}_a),\ v\in S\\\Adm(S,\rv{r})}}
 \rv{\omega}_\psi(S).
\]
The sum $\rv{\cZ}_a(\psi)$ is zero when the root is absent.

\begin{lemma}\label{lem:partition}
If $\int_a^1\psi(u)\,du\le a$, then
\begin{equation}\label{eq:weighted-sum-expectation}
 \E[\rv{\cZ}_a(\psi)]\le1.
\end{equation}
For every $S\subseteq V(\rv{H}_a)$ containing $v$ and satisfying
$\Adm(S,\rv{r})$, and every $B\subseteq V(\rv{H}_a)\setminus S$
whose vertices each have a higher-ranked neighbor in $S$,
\begin{equation}\label{eq:extension}
 \rv{\cZ}_a(\psi)\ge\rv{\omega}_\psi(S)\prod_{u\in B}(1+\psi(\rv{r}(u))).
\end{equation}
For each realization of the ranks, inequality~\eqref{eq:extension}
holds simultaneously for all such $S$ and $B$.
\end{lemma}

\begin{proof}
As throughout this upper-bound proof, the root has rank one. Put
$b\coloneqq\int_a^1\psi(u)\,du$. We first express $\E\rv{\cZ}_a(\psi)$ as a sum
over pairs of vertex sequences. We then show that, when $b=a$, each
pair contributes the probability that an auxiliary experiment outputs it.
These probabilities sum to one; the assumption $b\le a$ gives the bound.

\emph{Step 1: express the expected weighted sum using pairs of vertex sequences.}
For $0\le k\le n-1$, let $V_k$ be the set of tuples of $k$ distinct
vertices in $V\setminus\{v\}$. For $T=(y_1,\ldots,y_k)\in V_k$, let
$E_{T,a}$ be the event that exactly these nonroot vertices have ranks
at most $a$, in the increasing order $y_1,\ldots,y_k$. Then
\[
 \Prb(E_{T,a})=\frac{a^k(1-a)^{n-1-k}}{k!}.
\]
Let $H(T)$ be the residual graph after the greedy elimination process
has processed $T$ in order. This graph is determined by $T$.
Conditional on $E_{T,a}$, we have $\rv{H}_a=H(T)$, and all nonroot
vertices not listed in $T$ have independent uniform ranks on $(a,1)$.

For a graph $H$ and an integer $l\ge0$, write $\Cset_l(H)$ for the set of tuples
$(x_1,\ldots,x_l)$ of distinct vertices in $V(H)\setminus\{v\}$
such that, in $H$, each $x_i$ has a neighbor in $\{v,x_1,\ldots,x_{i-1}\}$.
If $v\notin V(H)$, this set is empty.
Otherwise, $\Cset_0(H)$ contains just the empty tuple; likewise
$V_0$ contains just the empty tuple.
Conditional on $E_{T,a}$, each set $S$ counted in $\rv{\cZ}_a(\psi)$
has a unique decreasing-rank ordering of its nonroot vertices.
The condition $\Adm(S,\rv{r})$ ensures that this tuple belongs to
$\Cset_{|S|-1}(H(T))$. Thus summing over the tuples in $\Cset_l(H(T))$
for all $l$, with an indicator for decreasing ranks, counts each
such set exactly once. For
$(x_1,\ldots,x_l)\in\Cset_l(H(T))$,
\begin{align}
 &\E\!\left[
 \mathbf1_{\{\rv{r}(x_1)>\cdots>\rv{r}(x_l)\}}
 \prod_{i=1}^l\psi(\rv{r}(x_i))\,\middle|\,E_{T,a}\right]
 \nonumber\\
 &\quad=\frac1{l!}\E\!\left[
       \prod_{i=1}^l\psi(\rv{r}(x_i))\,\middle|\,E_{T,a}\right]
       \label{eq:counting:proof:1}\\
 &\quad=\frac1{l!}\prod_{i=1}^l
       \E[\psi(\rv{r}(x_i))\mid E_{T,a}]
       =\frac{b^l}{l!(1-a)^l}.
       \label{eq:counting:proof:2}
\end{align}
Equation~\eqref{eq:counting:proof:1} uses symmetry of the product and
of the conditional rank distribution under all $l!$ orderings.
Equation~\eqref{eq:counting:proof:2} uses conditional independence.
For $l=0$, the product and the rank-order indicator are both one.

For $0\le k\le n-1$ and $0\le l\le n-1-k$, define
\[
 \Vset_{k,l}\coloneqq\{(T,C):T\in V_k,\ C\in\Cset_l(H(T))\}.
\]
The events $E_{T,a}$ partition the rank assignments, so the preceding
calculation gives
\begin{equation}\label{eq:totalsumVset}
 \E\rv{\cZ}_a(\psi)
 =\sum_{k=0}^{n-1}\sum_{l=0}^{n-1-k}
     |\Vset_{k,l}|\frac{a^kb^l(1-a)^{n-1-k-l}}{k!l!}.
\end{equation}

\emph{Step 2: construct an experiment with these coefficients when $b=a$.}
Independently select each vertex of $V\setminus\{v\}$ with probability
$a$ and, conditional on the selected set, put its vertices in a uniformly
random order $\rv{L}$. The following procedure splits an
input sequence $L$ into two ordered subsequences $T_{\mathrm{out}}$
and $C_{\mathrm{out}}$. Initialize both as empty, set $D\coloneqq\{v\}$ and
$G'\coloneqq G$, and process the vertices $u$ of $L$ in order. Apply the first
applicable rule:
\begin{enumerate}
 \item If $u\notin V(G')$, append $u$ to $T_{\mathrm{out}}$.
 \item If $u\in V(G')$ and has a neighbor in $D$, append $u$ to
       $C_{\mathrm{out}}$ and add $u$ to $D$.
 \item Otherwise, append $u$ to $T_{\mathrm{out}}$ and delete $u$
       and all its remaining neighbors from $G'$.
\end{enumerate}
At every step, $D$ consists of $v$ and the vertices of
$C_{\mathrm{out}}$. No vertex accepted by the third rule is in or
adjacent to $D$, so no vertex of $D$ is deleted. The first and third
rules perform precisely the greedy eliminations for the sequence
$T_{\mathrm{out}}$. Therefore the final graph is $H(T_{\mathrm{out}})$
and contains $D$. The second rule ensures that each vertex of
$C_{\mathrm{out}}$ has a neighbor in $\{v\}$ or earlier in
$C_{\mathrm{out}}$.
Thus $C_{\mathrm{out}}\in\Cset_{|C_{\mathrm{out}}|}(H(T_{\mathrm{out}}))$,
and the output belongs to
$\Vset_{|T_{\mathrm{out}}|,|C_{\mathrm{out}}|}$.

\emph{Step 3: identify all input sequences giving a specified output.}
Fix $(T,C)\in\Vset_{k,l}$. We claim that the procedure outputs $(T,C)$
exactly when $L$ is an interleaving of $T$ and $C$, preserving each
sequence's order. One direction follows because every input vertex
is appended to exactly one output sequence.

For the other direction, consider any such interleaving and induct on
its processed prefix. The current graph is the residual graph obtained
by processing the prefix of $T$, and the outputs are the corresponding
prefixes of $T$ and $C$. If the next vertex belongs to $T$ and is
rejected when the greedy algorithm processes $T$, it has already been
deleted and follows the first rule. If it is accepted when the greedy
algorithm processes $T$, it is present and has
no neighbor in $\{v\}$ or among the vertices of $C$: all those vertices
belong to the final residual graph $H(T)$. It therefore follows the
third rule. Finally, a vertex of $C$ is still present, and
$C\in\Cset_l(H(T))$ ensures that it is adjacent to $v$ or to an
earlier vertex of $C$.
It follows the second rule. This proves the claim, including the
orders of both outputs.

There are $\binom{k+l}{k}$ interleavings. Each has probability
$a^{k+l}(1-a)^{n-1-k-l}/(k+l)!$ as the sampled sequence $\rv{L}$.
Writing $\rv{T}_{\mathrm{out}},\rv{C}_{\mathrm{out}}$ for the random
outputs, we obtain
\[
 \Prb\{(\rv{T}_{\mathrm{out}},\rv{C}_{\mathrm{out}})=(T,C)\}
 =\frac{a^{k+l}(1-a)^{n-1-k-l}}{k!l!}.
\]
Summing the output probabilities and using $b\le a$ in
Equation~\eqref{eq:totalsumVset} yields
\[
 \E\rv{\cZ}_a(\psi)
 \le\sum_{k=0}^{n-1}\sum_{l=0}^{n-1-k}
       |\Vset_{k,l}|\frac{a^{k+l}(1-a)^{n-1-k-l}}{k!l!}=1.
\]
This proves~\eqref{eq:weighted-sum-expectation}.

\emph{Step 4: add vertices with higher-ranked neighbors in $S$.}
For~\eqref{eq:extension}, consider any permitted $S,B$ under the sampled ranks.
For every $B'\subseteq B$, each nonroot vertex of $S$ retains its
higher-ranked neighbor in $S$, and each vertex of $B'$ has a
higher-ranked neighbor in $S$ by assumption. Consequently,
$\Adm(S\cup B',\rv{r})$ holds for every $B'\subseteq B$.
The sets $S\cup B'$ are distinct and are all counted in
$\rv{\cZ}_a(\psi)$, so
\begin{align*}
 \rv{\cZ}_a(\psi)
 \ge\sum_{B'\subseteq B}
       \prod_{u\in(S\cup B')\setminus\{v\}}\psi(\rv{r}(u))
 =\rv{\omega}_\psi(S)
       \sum_{B'\subseteq B}\prod_{u\in B'}\psi(\rv{r}(u))
 =\rv{\omega}_\psi(S)\prod_{u\in B}(1+\psi(\rv{r}(u))).
\end{align*}
\end{proof}

\subsubsection{Integrating over time to bound \texorpdfstring{$\rv{X}$}{X}}\label{sec:continuous-weights}

Fix an exponent $s>1$. Our goal is to bound an exponential moment of
$\rv{X}$. We first derive an inequality relating $\rv{X}$ to an auxiliary
quantity $\rv{D}$, where
\begin{equation}\label{eq:count-and-gap}
 \rv{X}\coloneqq\sum_{u\in\rv{\cR}\setminus\{v\}}\rv{\tau}(u)^s,
 \qquad
 \rv{D}\coloneqq\sum_{u\in\rv{\cR}\setminus\{v\}}
       \rv{\tau}(u)^s\ln\frac{\rv{r}(u)}{\rv{\tau}(u)}.
\end{equation}
Both are nonnegative, and
$\rv{X}=\rv{M}_s-\rv{\tau}(v)^s\ge\rv{M}_s-1$. It suffices to
bound an exponential moment of $\rv{X}$. The auxiliary quantity
$\rv{D}$ sums the logarithmic ratios
$\ln(\rv{r}(u)/\rv{\tau}(u))$ with weights $\rv{\tau}(u)^s$. An accepted
vertex contributes zero because its rank equals its elimination time.
All vertex sums below exclude the root.

Put $c_s\coloneqq\ln(s-1)-1$. The weighted sum lemma gives the following
inequality relating $\rv{X}$ and $\rv{D}$.
\begin{lemma}[A bound on $\rv{X}$ in terms of $\rv{D}$]\label{lem:one-cutoff}
For every $s>1$, there is a nonnegative real-valued random variable
$\rv{L}_1$ such that
\begin{equation}\label{eq:one-cutoff-comparison}
 c_s\rv{X}\le s\rv{D}+\rv{L}_1,
 \qquad \E e^{\rv{L}_1}\le2.
\end{equation}
\end{lemma}

\begin{proof}
The set $\rv{P}_t$ contains exactly the evaluated vertices $u$ with
$t<\rv{\tau}(u)$. Integrating the number of nonroot vertices in $\rv{P}_t$
over time gives
\begin{equation}\label{eq:vertex-count-average}
 \tau^s=s\int_0^\tau t^{s-1}\,d t,
 \qquad
 \rv{X}=s\int_0^1t^{s-1}|\rv{P}_t\setminus\{v\}|\,d t.
\end{equation}
Thus a bound on $|\rv{P}_t\setminus\{v\}|$ at each time $t$
can be averaged to recover $\rv{X}$. However, Lemma~\ref{lem:partition}
controls the products $\rv{\omega}_\psi(S)$ and does not directly bound
the number of nonroot vertices in $\rv{P}_t$.
We therefore choose a function $w_t$ and integrate the negative logarithm
of $\prod_{u\in\rv{P}_t\setminus\{v\}}w_t(\rv{r}(u))$ to obtain the combination
$s\rv{D}-c_s\rv{X}$.

\paragraph{Choosing the weight function.}
To use Lemma~\ref{lem:partition} in $\rv{H}_t$, the weight must have
integral at most $t$. A power $(t/r)^s$ has negative logarithm
$s\ln(r/t)$; integrating this against $t^{s-1}$ up to the elimination
time $\tau$ produces both $\tau^s$ and $\tau^s\ln(r/\tau)$.
This motivates the weight
\[
 w_t:(t,1)\to[0,\infty),\qquad w_t(r)\coloneqq(s-1)\left(\frac{t}{r}\right)^s.
\]
The factor $s-1$ ensures that the integral of $w_t$ is at most $t$:
\begin{equation}\label{eq:power-weight-normalization}
 \int_t^1w_t(r)\,d r=t(1-t^{s-1})\le t.
\end{equation}
Define
\begin{align*}
 \rv{E}(t)
 \coloneqq-\ln\left(\prod_{u\in\rv{P}_t\setminus\{v\}}w_t(\rv{r}(u))\right)
 =\sum_{u\in\rv{P}_t\setminus\{v\}}
       \left(s\ln\frac{\rv{r}(u)}t-\ln(s-1)\right),
\end{align*}
with $\rv{E}(t)=0$ when $\rv{P}_t$ is empty. The random variable
$\rv{E}(t)$ may be negative: this occurs when the product of weights
exceeds one.

To see what averaging $\rv{E}(t)$ over time measures, fix one evaluated
vertex with elimination time $\tau$ and rank $r$. It belongs to
$\rv{P}_t$ exactly when $t<\tau$, and
\begin{equation}\label{eq:one-cutoff-identity}
 s\int_0^\tau t^{s-1}
       \left(s\ln\frac rt-\ln(s-1)\right)\,d t
 =\tau^s\left(s\ln\frac r\tau+1-\ln(s-1)\right).
\end{equation}
Summing this identity gives
\begin{equation}\label{eq:gap-average}
 s\int_0^1t^{s-1}\rv{E}(t)\,d t=s\rv{D}-c_s\rv{X}.
\end{equation}
The term $\rv{D}$ arises because the weights depend on ranks,
whereas the integral for each vertex ends at its elimination time.

By~\eqref{eq:power-weight-normalization} and
Lemma~\ref{lem:partition}, the nonnegative random variable
$\rv{\Lambda}_t\coloneqq\ln(1+\rv{\cZ}_t(w_t))$ satisfies
$\E e^{\rv{\Lambda}_t}\le2$.
When $\rv{P}_t$ is nonempty, it contains $v$ and each nonroot vertex
has a higher-ranked neighbor in $\rv{P}_t$. Thus \eqref{eq:extension}
with $S=\rv{P}_t$ and $B=\varnothing$ gives
$\exp(-\rv{E}(t))\le\rv{\cZ}_t(w_t)\le e^{\rv{\Lambda}_t}$.
Taking negative logarithms yields
\begin{equation}\label{eq:first-bound}
 \rv{E}(t)\ge-\rv{\Lambda}_t.
\end{equation}
The same inequality holds when $\rv{P}_t$ is empty.
Averaging with density $st^{s-1}$ and using~\eqref{eq:gap-average}
gives $s\rv{D}-c_s\rv{X}\ge-\rv{L}_1$, where
\[
 \rv{L}_1\coloneqq s\int_0^1t^{s-1}\rv{\Lambda}_t\,d t.
\]

Averaging also preserves the bound on the exponential moment. More
generally, for a measurable family $(\rv{\Lambda}_z)_{z\in J}$ of nonnegative
random variables with $\E e^{\rv{\Lambda}_z}\le2$ and a deterministic probability
measure $\mu$ on $J$, Jensen's inequality gives
\begin{equation}\label{eq:aggregate}
 \E\exp\left(\int_J\rv{\Lambda}_z\,d\mu(z)\right)
 \le\int_J\E e^{\rv{\Lambda}_z}\,d\mu(z)\le2.
\end{equation}
Applying this to $(\rv{\Lambda}_t)_{t\in(0,1)}$ with
$d\mu(t)\coloneqq st^{s-1}\,d t$ gives
$\E e^{\rv{L}_1}\le2$. No independence among the random variables
$\rv{\Lambda}_t$ is needed.
Vertexwise integration is valid because the graph is finite and
$t^{s-1}\ln(1/t)$ is integrable.
\end{proof}

\subsubsection{Bounding \texorpdfstring{$\rv{D}$}{D}}\label{sec:two-cutoff-gap}

\paragraph{Expressing \texorpdfstring{$\rv{D}$}{D} as an integral over two times.}
Fix a nonroot evaluated vertex with elimination time $\tau$ and rank $r>\tau$.
At a time $t$ with $\tau\le t<r$, this vertex has already been eliminated,
but its own processing time has not yet arrived. The logarithm
$\ln(r/\tau)$ is the integral of $d t/t$ over this interval. Combining it with
$\tau^s=s\int_0^\tau a^{s-1}\,d a$ gives
\[
 \tau^s\ln\frac r\tau
 =s\int_0^\tau a^{s-1}\,d a\int_\tau^r\frac{d t}{t}.
\]
Thus the contribution comes from pairs of times satisfying
\begin{equation}\label{eq:cutoff-rectangle}
 0<a<\tau\le t<r.
\end{equation}
The condition $a<\tau\le t$ places the vertex in $\rv{H}_a$ but
outside $\rv{H}_t$; the condition $t<r$ places its rank above $t$.

For $0<a<t<1$, collect the nonroot evaluated vertices satisfying
this condition in
\begin{align*}
 \rv{B}_{a,t}
 &\coloneqq\{x\in\rv{\cR}\setminus\{v\}:
                  a<\rv{\tau}(x)\le t<\rv{r}(x)\}\\
 &=\{x\in(\rv{P}_a\setminus\rv{P}_t)\setminus\{v\}:
                  \rv{r}(x)>t\}.
\end{align*}
Summing the integral identity over all nonroot evaluated vertices gives
\[
 \rv{D}=s\int_0^1\int_0^t
       a^{s-1}|\rv{B}_{a,t}|\,d a\,\frac{d t}{t}.
\]
Thus we seek bounds on the contributions of $\rv{B}_{a,t}$ that can
be integrated to bound $\rv{D}$.

\paragraph{Adding subsets of \texorpdfstring{$\rv{B}_{a,t}$ to $\rv{P}_t$}{B(a,t) to Pt}.}
The vertices of $\rv{B}_{a,t}$ are absent from $\rv{H}_t$ but belong
to $\rv{H}_a$. We therefore apply the weighted sum lemma in $\rv{H}_a$,
using sets obtained by adding subsets of $\rv{B}_{a,t}$ to $\rv{P}_t$.
To justify this application, observe that by early stopping and the increasing
rank order of neighbor evaluations, the first caller of each
$x\in\rv{B}_{a,t}$ satisfies
\[
 \rv{\tau}(\rv{p}(x))\ge\rv{r}(x)>t
\]
by~\eqref{eq:edge}, so it belongs to $\rv{P}_t$ and has higher rank
than $x$. Hence, when $\rv{P}_t$ is nonempty, adding any subset of
$\rv{B}_{a,t}$ to $\rv{P}_t$ gives a subset of $V(\rv{H}_a)$ that
contains $v$ and in which each nonroot vertex has a higher-ranked
neighbor within the set.
For nonempty $\rv{P}_t$, applying~\eqref{eq:extension} with
$S=\rv{P}_t$ and $B=\rv{B}_{a,t}$ includes a factor
$1+\psi(\rv{r}(x))$ for each additional vertex $x\in\rv{B}_{a,t}$.
Taking logarithms yields a sum over $\rv{B}_{a,t}$; the proof below
chooses weights so that integrating the resulting bound recovers $\rv{D}$.

The resulting bound on $\rv{D}$ involves the same combination
$s\rv{D}-c_s\rv{X}$ as the integral in~\eqref{eq:gap-average},
allowing us to eliminate $\rv{D}$.

\begin{lemma}[An additional inequality for $\rv{D}$ and $\rv{X}$]\label{lem:two-cutoffs}
For every $s>1$, there are coefficients $u_s,w_s>0$
and a nonnegative real-valued random variable $\rv{L}_2$ such that
\begin{equation}\label{eq:two-cutoff-comparison}
 \rv{D}\le u_s\rv{L}_2+u_s(s\rv{D}-c_s\rv{X})+w_s\rv{X},
 \qquad \E e^{\rv{L}_2}\le2.
\end{equation}
The coefficients are given explicitly in~\eqref{eq:cutoff-coefficients}.
\end{lemma}

\begin{proof}
\emph{Step 1: rescale the weights for $\rv{H}_a$.}
The weight $w_t$ has integral at most $t$, but we now apply
Lemma~\ref{lem:partition} in $\rv{H}_a$, where the weight's integral
must be at most $a$. Multiplying by $a/t$ gives the required weight:
\[
 w_{a,t}:(a,1)\to[0,\infty),\qquad
 w_{a,t}(r)\coloneqq(s-1)\frac{a}{t}\left(\frac{t}{r}\right)^s\mathbf1_{\{r>t\}}.
\]
Its integral is $a(1-t^{s-1})\le a$. Thus
$\rv{\Lambda}_{a,t}\coloneqq\ln(1+\rv{\cZ}_a(w_{a,t}))$ is nonnegative and
satisfies $\E e^{\rv{\Lambda}_{a,t}}\le2$.
For nonempty $\rv{P}_t$, every nonroot vertex has rank greater than $t$.
Replacing $w_t$ by $w_{a,t}$ therefore multiplies each factor in
$\rv{\omega}_{w_t}(\rv{P}_t)=e^{-\rv{E}(t)}$ by $a/t$, giving
\[
\begin{aligned}
 \rv{\omega}_{w_{a,t}}(\rv{P}_t)
 &=\left(\frac{a}{t}\right)^{|\rv{P}_t\setminus\{v\}|}\rv{\omega}_{w_t}(\rv{P}_t)\\
 &=\exp\left(-\rv{E}(t)-\ln\frac{t}{a}|\rv{P}_t\setminus\{v\}|\right).
\end{aligned}
\]
Apply~\eqref{eq:extension} with $S=\rv{P}_t$ and $B=\rv{B}_{a,t}$,
and take logarithms. This gives
\[
 \sum_{x\in\rv{B}_{a,t}}
       \ln\left(1+(s-1)\frac{a}{t}\left(\frac{t}{\rv{r}(x)}\right)^s\right)
 \le\rv{\Lambda}_{a,t}+\rv{E}(t)
                 +\ln\frac{t}{a}|\rv{P}_t\setminus\{v\}|.
\]
By concavity,
$\ln(1+(s-1)(a/t)z)\ge z\ln(1+(s-1)a/t)$ for $0\le z\le1$.
Since $\rv{r}(x)>t$ for $x\in\rv{B}_{a,t}$, we obtain
\begin{equation}\label{eq:second-bound}
 \sum_{x\in\rv{B}_{a,t}}\left(\frac{t}{\rv{r}(x)}\right)^s
 \le\frac{\rv{\Lambda}_{a,t}+\rv{E}(t)
               +\ln\frac{t}{a}|\rv{P}_t\setminus\{v\}|}
              {\ln\left(1+(s-1)\frac{a}{t}\right)}.
\end{equation}
If $\rv{P}_t$ is empty, $\rv{B}_{a,t}$ is empty too, and this bound
still holds.

\emph{Step 2: integrate to obtain $\rv{D}$.}
Fix a nonroot evaluated vertex with elimination time $\tau$ and rank $r$.
Its contribution to the
left side of~\eqref{eq:second-bound} is $(t/r)^s$ on the rectangle
$a<\tau\le t<r$. We choose a weight so that integrating this contribution
gives $\tau^s\ln(r/\tau)$.
The useful derivative is
\[
 \frac{d}{d\ln t}\left(\left(\frac{t}{r}\right)^s\ln\frac t\tau\right)
 =\left(\frac{t}{r}\right)^s\left(1+s\ln\frac t\tau\right).
\]
The factor on the right can be produced by integrating over
$a\in(0,\tau)$, since
\[
 s^2\int_0^\tau a^{s-1}\ln\frac ta\,d a
 =\tau^s\left(1+s\ln\frac t\tau\right).
\]
These two identities suggest integrating against
$s^2a^{s-1}\ln(t/a)\,d a\,d t/t$: indeed,
\begin{equation}\label{eq:gap-recovery}
 s^2\int_\tau^r\left(\frac{t}{r}\right)^s\int_0^\tau
       a^{s-1}\ln\frac ta\,d a\,\frac{d t}{t}
 =\tau^s\ln\frac r\tau.
\end{equation}
Consequently, integrating~\eqref{eq:second-bound} with this weight
makes its left side exactly $\rv{D}$.

\emph{Step 3: integrate the right side and identify the coefficients.}
Set $\lambda\coloneqq a/t$. The integration measure on the right side
of~\eqref{eq:second-bound} then factors as
\[
 \frac{s^2a^{s-1}\ln\frac{t}{a}}{t\ln\left(1+(s-1)\frac{a}{t}\right)}\,d a\,d t
 =\bigl(st^{s-1}\,d t\bigr)
   \frac{s\lambda^{s-1}\ln\frac{1}{\lambda}}
        {\ln(1+(s-1)\lambda)}\,d\lambda.
\]
The measure $st^{s-1}\,d t$ has total mass one. The measure in
$\lambda=a/t$ in the second factor has total mass $u_s$.
Integrating it with the additional factor $\ln(1/\lambda)$ from the
rescaling gives $w_s$:
\begin{equation}\label{eq:cutoff-coefficients}
 \begin{aligned}
 u_s&\coloneqq s\int_0^1
       \frac{\lambda^{s-1}\ln\frac{1}{\lambda}}
            {\ln(1+(s-1)\lambda)}\,d\lambda,\\
 w_s&\coloneqq s\int_0^1
       \frac{\lambda^{s-1}\ln^2\frac{1}{\lambda}}
            {\ln(1+(s-1)\lambda)}\,d\lambda.
 \end{aligned}
\end{equation}
Both are positive and finite for $s>1$.
Indeed, $1/\ln(1+(s-1)\lambda)=O(1/\lambda)$ as $\lambda\downarrow0$,
and $\lambda^{s-2}\ln^2(1/\lambda)$ is integrable near zero for $s>1$.
The $\rv{\Lambda}_{a,t}$ term therefore has total integration weight
$u_s$. Normalize it to define
\[
 \rv{L}_2\coloneqq\frac{s^2}{u_s}\int_0^1\int_0^t
       \frac{a^{s-1}\ln\frac{t}{a}}{t\ln\left(1+(s-1)\frac{a}{t}\right)}
       \rv{\Lambda}_{a,t}\,d a\,d t.
\]
Its weights are nonnegative and have total mass one,
so~\eqref{eq:aggregate} gives $\E e^{\rv{L}_2}\le2$.
For the other two terms, use~\eqref{eq:gap-average}
and~\eqref{eq:vertex-count-average}:
\begin{equation}\label{eq:integrated}
 \rv{D}\le u_s\rv{L}_2
       +u_s\underbrace{(s\rv{D}-c_s\rv{X})}
                    _{\text{average of }\rv{E}(t)}
       +w_s\rv{X}.
\end{equation}
This is~\eqref{eq:two-cutoff-comparison}.

All exchanges of sums, integrals, and expectations are justified by
nonnegativity or absolute integrability for $s>1$.
\end{proof}

\subsubsection{Eliminating \texorpdfstring{$\rv{D}$}{D} and choosing the exponent}\label{sec:cutoff-combination}

Lemmas~\ref{lem:one-cutoff} and~\ref{lem:two-cutoffs} give inequalities
in the target $\rv{X}$ and the auxiliary quantity $\rv{D}$. Define
\begin{align}
 p_s&\coloneqq su_s,\label{eq:continuous-p}\\
 \kappa_s&\coloneqq c_s-sw_s=\ln(s-1)-1-sw_s.
       \label{eq:continuous-kappa}
\end{align}
We will need $p_s<1$ so that $\rv{D}$ can be eliminated in the correct
direction, and $\kappa_s>0$ so that a positive coefficient remains
on $\rv{X}$.

Indeed, multiplying~\eqref{eq:two-cutoff-comparison} by $s$ and
collecting terms gives
\[
 (1-p_s)s\rv{D}+(p_sc_s-sw_s)\rv{X}\le p_s\rv{L}_2.
\]
Equation~\eqref{eq:one-cutoff-comparison} gives
$s\rv{D}\ge c_s\rv{X}-\rv{L}_1$.
If $0<p_s<1$, substituting this lower bound into the preceding
inequality eliminates $\rv{D}$ and yields
\begin{equation}\label{eq:convex-log}
 \underbrace{\bigl((1-p_s)c_s+p_sc_s-sw_s\bigr)}_{\kappa_s}
       \rv{X}
 \le p_s\rv{L}_2+(1-p_s)\rv{L}_1.
\end{equation}
The right-hand side of~\eqref{eq:convex-log} is a convex combination
of $\rv{L}_1$ and $\rv{L}_2$.
If also $\kappa_s>0$, Jensen's
inequality gives
\[
 \E e^{\kappa_s\rv{X}}
 \le p_s\E e^{\rv{L}_2}+(1-p_s)\E e^{\rv{L}_1}\le2.
\]
Together with $\rv{M}_s-1\le\rv{X}$, this proves
\begin{equation}\label{eq:continuous-mgf}
 \E e^{\kappa_s(\rv{M}_s-1)}\le\E e^{\kappa_s\rv{X}}\le2
 \qquad\text{if }0<p_s<1\text{ and }\kappa_s>0.
\end{equation}

The coefficient conditions also explain the choice of exponent.
For $s=2,3$, $c_s=\ln(s-1)-1<0$, and subtracting $sw_s>0$
cannot leave $\kappa_s>0$. At $s=4$, using
$\ln(1+3\lambda)\le\ln4$ in~\eqref{eq:cutoff-coefficients} gives
\[
 4w_4=16\int_0^1
       \frac{\lambda^3\ln^2\frac{1}{\lambda}}{\ln(1+3\lambda)}\,d\lambda
 \ge\frac{16}{\ln4}\cdot\frac{2}{4^3}
 =\frac{1}{2\ln4}>\ln3-1=c_4.
\]
Thus $\kappa_4<0$ as well. The following bounds show that $s=5$
satisfies both conditions, making it the first integer exponent $s>1$
for which this calculation bounds an exponential moment of $\rv{X}$
with a positive coefficient in the exponent.
Any noninteger exponent satisfying the same conditions can be used
in~\eqref{eq:weighted-probe-tail}, giving
$O(\Delta^{s+1}(1+\lambda))$ probes with probability at least $1-e^{-\lambda}$.

\begin{proof}[Proof of Lemma~\ref{lem:weighted-count}]
Take $s=5$. The coefficient bound in
Appendix~\ref{sec:continuous-coefficients}
(Lemma~\ref{lem:continuous-coefficients}) gives
\[
 0<u_5<\frac15,\qquad \ln4-1-5w_5\ge\frac1{160}.
\]
Thus $p_5=5u_5\in(0,1)$ and
$\kappa_5=\ln4-1-5w_5\ge1/160>0$. Equation~\eqref{eq:continuous-mgf}
gives $\E e^{\kappa_5\rv{X}}\le2$ for
$\rv{X}=\sum_{u\in\rv{\cR}\setminus\{v\}}\rv{\tau}(u)^5$.
Since $\rv{M}_5-1\le\rv{X}$ and $\rv{X}\ge0$,
\[
 \E e^{(\rv{M}_5-1)/160}
 \le\E e^{\rv{X}/160}\le\E e^{\kappa_5\rv{X}}\le2.
\]
This proves~\eqref{eq:M-mgf}.
\end{proof}

Together with Lemma~\ref{lem:absorption}, this bound gives
$\Prb[\rv{U}>t\Delta^5]\le e^{-\Omega(t)}$ for sufficiently large $t$.
Scanning the
adjacency lists costs at most $\Delta+1$ probes per evaluated vertex,
which completes the $O(\Delta^6)$ tail bound of Theorem~\ref{thm:rgmis}
as shown in Section~\ref{sec:upper-outline}.

%

\section{A Lower-Bound Construction for Arbitrary MIS}
\label{sec:amis-lb}

We prove the $\Omega(\Delta^{3/2})$ probe lower bound in
Theorem~\ref{thm:arbitrary-mis-lower}, using the model of
Section~\ref{sec:preliminaries}. In our two random graph constructions,
the probabilities that a random query vertex belongs to the chosen MIS
differ by at least a positive constant, regardless of how the algorithm
chooses the MIS.
The constructions hide their difference in a small number of adjacency-list
positions.

The construction below contains large cliques, so the theorem requires
correctness on general graphs of the permitted maximum degree.

\subsection{Two distributions of graphs and query vertices}
\label{subsec:amis-lb-distributions}

We construct two graph distributions, $\mathcal D_0$ and $\mathcal D_1$.
Each construction includes a vertex set $A$ from which the query vertex
is chosen uniformly. The set $A$ is not revealed to the algorithm.
For sufficiently large $\Delta$, with probability tending to one as
the graph size grows, a graph sampled from $\mathcal D_0$ will force
every MIS to contain at least a quarter of the vertices in $A$.
In $\mathcal D_1$, cliques of size eight inside $A$ will limit every
independent set to at most
$|A|/8$ vertices of $A$. Since the query vertex is uniform in $A$,
these bounds yield different probabilities that it belongs to the MIS.

We construct the random edges by pairing \emph{half-edges}: each is
one end of an edge attached to a vertex, and pairing two ends creates
an edge between their vertices. Vertices outside $A$ will lie in cliques
of size $k$ and have $\ell$ half-edges each, in addition to the prescribed
clique edges. Put
\begin{equation}
 \ell\coloneqq\left\lceil(\log \Delta)^2\right\rceil,
 \qquad k\coloneqq\Delta-\ell+1.
 \label{eq:amis-lb-parameters}
\end{equation}
All logarithms are natural.  We take $\Delta$ sufficiently large that
$7\le\ell<\Delta/4$. The clique size $k$ makes the total degree
$k-1+\ell=\Delta$. Choose a positive integer $m$, the number of large cliques,
so that
\begin{equation}
 N\coloneqq\frac{mk\ell}{\Delta}
 \quad\hbox{is an integer divisible by $8$},
 \qquad n\coloneqq N+mk.
 \label{eq:amis-lb-sizes}
\end{equation}
For example, every positive multiple of $8\Delta$ is an admissible choice of
$m$. We will choose $m$ sufficiently large later.
We first work with unlabeled vertices divided into
\[
 A\mathbin{\dot\cup}B,
 \qquad |A|=N,
 \qquad B=C_1\mathbin{\dot\cup}\cdots\mathbin{\dot\cup}C_m,
 \qquad |C_j|=k.
\]
Place a clique on every $C_j$.  At each vertex of $B$, reserve $\ell$
half-edges, in addition to its $k-1$ clique edges.  There are
$mk\ell=N\Delta$ such half-edges in total.

\paragraph{The distribution $\mathcal D_0$.}
The set $A$ is independent.  Give each vertex of $A$ exactly $\Delta$
half-edges, and match the $N\Delta$ half-edges on this side bijectively and
uniformly to the $N\Delta$ half-edges of $B$.  Before simplification,
each vertex has degree $\Delta$, counting multiplicity.

\paragraph{The distribution $\mathcal D_1$.}
Partition $A$ uniformly into sets of size $8$ and place a clique on each
set.  Give every vertex of $A$ exactly $\Delta-7$ half-edges.  From
the $N\Delta$ half-edges of $B$, choose a uniform subset of size
$7N$ and pair its members by a uniform perfect matching.  This produces
$B$--$B$ edges.  Match the remaining $N(\Delta-7)$ half-edges bijectively and
uniformly to the half-edges of $A$.  Before simplification,
every vertex again has degree $\Delta$. A uniformly
chosen half-edge at $B$ is assigned to a $B$--$B$ edge with
probability exactly $7/\Delta$ before any conditioning.

\paragraph{Simple graphs, labels, and list orders.}
In either construction, delete loops and retain one copy of each
parallel edge.  Retain every edge of the prescribed cliques.  The
resulting graph is simple and has maximum degree at most $\Delta$.  It still
contains a $K_k$, so its maximum degree is at least $\Delta-\ell$.
Independently assign the labels $[n]$ by a uniform bijection, and choose
an independent uniform permutation of the distinct neighbors at every
vertex.  These permutations are the oracle's adjacency-list orders.

Finally choose the query vertex uniformly from $A$.  We also use
$\mathcal D_i$ for the resulting distribution of the graph, list orders,
and query vertex, and write $(\boldsymbol G_i,\boldsymbol v_i)$ for a
sample, with $\boldsymbol G_i$ including the list orders as part of the
oracle input. Neither $A$ nor the clique partition is revealed. These
random choices are independent of the algorithm's shared tape.

\begin{figure}[!htbp]
\centering
\begin{tikzpicture}[
  x=1cm,y=1cm,font=\small,
  vertex/.style={circle,draw=black,fill=white,inner sep=0pt,minimum size=4pt},
  a block/.style={draw=ubOrange,fill=ubOrange!8,rounded corners=3pt},
  b block/.style={draw=ubBlue,fill=ubBlue!8,rounded corners=3pt},
  connection/.style={draw=black!65,line width=.65pt},
  note/.style={font=\footnotesize,align=center}
]
\foreach \shift/\side in {0/0,7.4/1} {
  \begin{scope}[xshift=\shift cm]
    \node at (3.3,5.25) {$\mathcal D_{\side}$};
    \ifnum\side=0
      \path[a block] (.45,3.65) rectangle (6.15,4.8);
      \node at (3.3,4.5) {$A$: independent};
    \else
      \node at (3.3,4.65) {$A$: disjoint copies of $K_8$};
      \path[a block] (.6,3.65) rectangle (2.9,4.35);
      \path[a block] (3.7,3.65) rectangle (6,4.35);
      \node[note] at (1.75,4.14) {$K_8$};
      \node[note] at (4.85,4.14) {$K_8$};
      \draw[connection] (1.1,3.85) -- (2.4,3.85);
      \draw[connection] (4.2,3.85) -- (5.5,3.85);
    \fi
    \path[b block] (.35,.85) rectangle (2.35,2.05);
    \path[b block] (4.25,.85) rectangle (6.25,2.05);
    \node at (1.35,1.15) {$C_1\cong K_k$};
    \node at (5.25,1.15) {$C_m\cong K_k$};
    \node at (3.3,1.45) {$\cdots$};
    \draw[connection] (1.1,3.85) -- (1.35,1.7);
    \draw[connection] (2.4,3.85) -- (5.25,1.7);
    \draw[connection] (4.2,3.85) -- (1.35,1.7);
    \draw[connection] (5.5,3.85) -- (5.25,1.7);
    \ifnum\side=0
      \node[note,fill=white,inner sep=3pt] at (3.3,2.85)
        {$\Delta$ edges to $B$\\per vertex of $A$};
    \else
      \node[note,fill=white,inner sep=3pt] at (3.3,2.85)
        {$\Delta-7$ edges to $B$\\per vertex of $A$};
      \draw[connection] (1.35,1.7) -- (5.25,1.7);
      \node[note,fill=white,inner sep=2pt] at (3.3,.3)
        {$7/\Delta$ of the half-edges at $B$\\are paired within $B$};
    \fi
    \foreach \x in {1.1,2.4,4.2,5.5}
      \node[vertex] at (\x,3.85) {};
    \node[vertex] at (1.35,1.7) {};
    \node[vertex] at (5.25,1.7) {};
    \node[note] at (3.3,-.65)
      {At each vertex of $B$:\\$\Delta-\ell$ clique edges $+\ \ell$ half-edges};
  \end{scope}
}
\end{tikzpicture}
\caption{The two constructions before loops and parallel edges are
removed. Only representative vertices and edges are drawn; shaded boxes
indicate vertex sets, and all edges within each prescribed clique are
present. Each vertex has degree $\Delta$, counting multiplicity. In
$\mathcal D_1$, each vertex of $A$ has seven internal edges and $\Delta-7$
edges to $B$; exactly $7N$ half-edges at $B$ are paired within $B$.
The query vertex is uniform in $A$; neither the partition nor the
displayed grouping is revealed to the algorithm.}
\label{fig:amis-lb-distributions}
\end{figure}
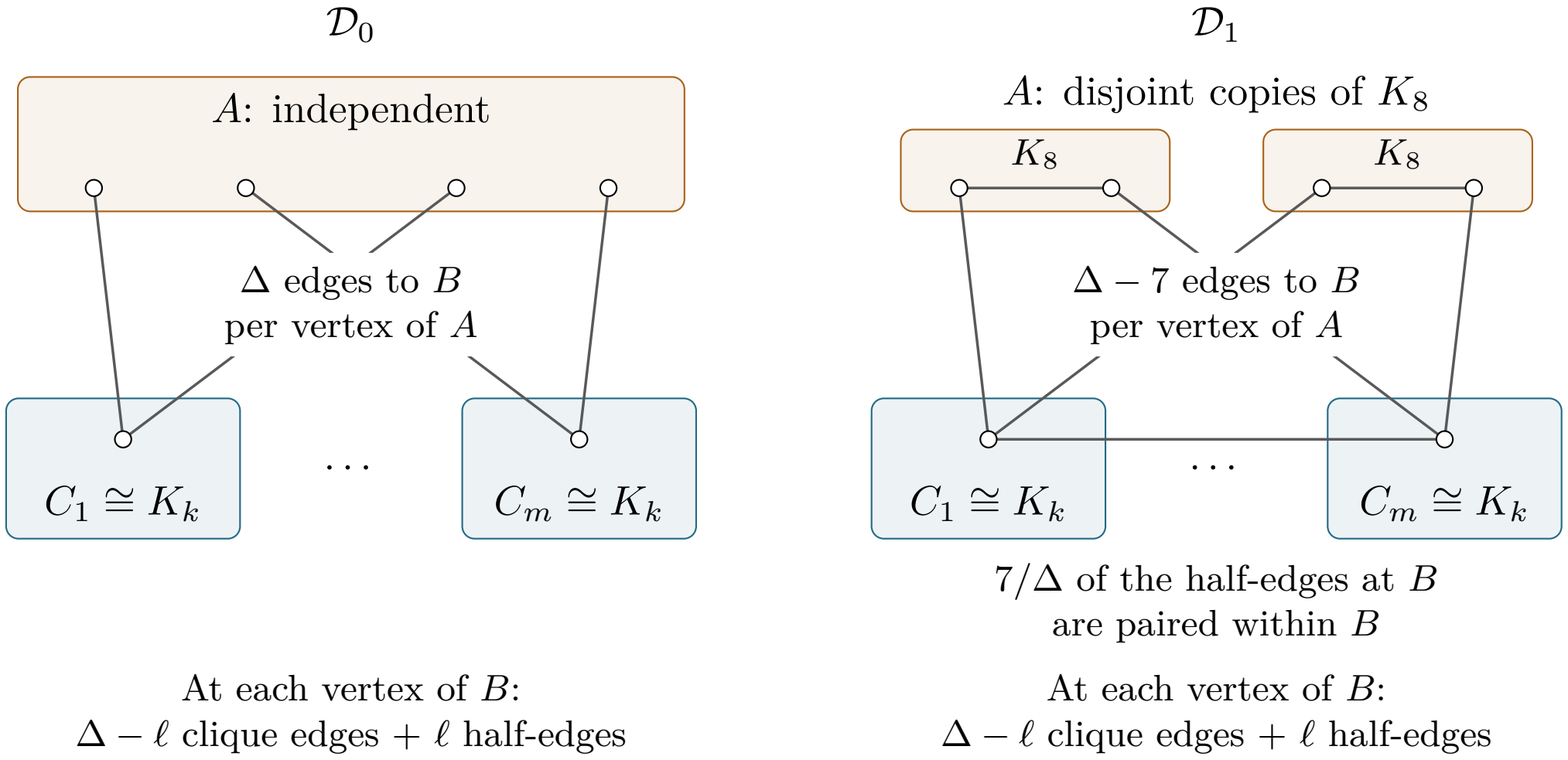

Figure~\ref{fig:amis-lb-distributions} summarizes the two constructions.
\FloatBarrier

\subsection{The number of vertices of \texorpdfstring{$A$}{A} in an MIS}
\label{subsec:amis-lb-coverage}

An MIS selects at most one vertex from each clique in $B$. In
$\mathcal D_0$, maximality then forces every vertex of $A$ with no neighbor
among those selections into the MIS. We first bound the number of vertices
of $A$ with no neighbor among the selections, simultaneously over all such
selections.

\begin{lemma}[Vertices of $A$ with no neighbor in a selection from $B$]
\label{lem:amis-lb-coverage}
There is an absolute constant $c_*>0$ such that, for all sufficiently
large $\Delta$ and then all sufficiently large admissible $m$, the graph $\boldsymbol G$
sampled in $\mathcal D_0$ has the following property except with
probability at most
\[
 \eta_{\Delta,m}
   \coloneqq\exp\!\left(m\log(k+1)-c_*N\right).
\]
Every $S\subseteq B$ with $|S\cap C_j|\le1$ for all $j$ satisfies
\begin{equation}
 |A\setminus N_{\boldsymbol G}(S)|\ge \frac{N}{4}.
 \label{eq:amis-lb-coverage}
\end{equation}
For every sufficiently large fixed $\Delta$, $\eta_{\Delta,m}$ tends to zero as
$m\to\infty$ through the admissible choices.
\end{lemma}

\begin{proof}
Every permitted selection extends to a set with one vertex per clique.
Adding vertices to $S$ can only decrease $|A\setminus N_{\boldsymbol G}(S)|$, so
it suffices to prove the bound for all $S$ with
$|S\cap C_j|=1$ for every $j$. Fix such an $S$ before revealing the
random half-edge matching, and put $h\coloneqq m\ell=N\Delta/k$.
The $h$ partners on the $A$ side form
a uniform $h$-element subset of the $N\Delta$ half-edges of $A$.  Let
$\boldsymbol U_S$ be the number of vertices of $A$ none of whose $\Delta$ half-edges
are selected.  With $(x)_{\Delta}\coloneqq x(x-1)\cdots(x-\Delta+1)$, we have exactly
\begin{equation}
 \mathbb E\boldsymbol U_S
   =N\frac{(N\Delta-\frac{N\Delta}{k})_{\Delta}}{(N\Delta)_{\Delta}}.
 \label{eq:amis-lb-uncovered-mean}
\end{equation}
For fixed $\Delta$, the ratio tends to $(1-1/k)^\Delta$ as $m\to\infty$.
As $\Delta\to\infty$, $k/\Delta\to1$ and $(1-1/k)^\Delta\to e^{-1}>1/3$.
Thus the expectation is at least $N/3$ in the asserted range.

For completeness, the required concentration can be obtained directly
from the sampling process.  Expose an ordered sample without
replacement of the $h$ selected half-edges. If $\mathcal F_j$ records
the first $j$ draws, the Doob martingale is
$\boldsymbol Y_j\coloneqq\mathbb E[\boldsymbol U_S\mid\mathcal F_j]$,
for $0\le j\le h$. Its endpoints are
$\boldsymbol Y_0=\mathbb E\boldsymbol U_S$ and
$\boldsymbol Y_h=\boldsymbol U_S$. Conditional completions after two possible
choices for the next half-edge can be coupled by swapping those two
half-edges.  Their final sampled subsets then differ by at most one
exchange, which changes the number of vertices of $A$ with no selected
half-edge by at most two. Consequently each martingale difference has
absolute value at most two. Since $h=N\Delta/k\le2N$, the
Azuma--Hoeffding inequality yields, for an absolute constant $c_*>0$,
\begin{equation}
 \Pr[\boldsymbol U_S<\frac{N}{4}]
   \le\exp\!\left(-\frac{\left(\frac{N}{12}\right)^2}{8h}\right)
   \le e^{-c_*N}.
 \label{eq:amis-lb-coverage-tail}
\end{equation}
There are exactly $k^m$ choices of $S$ with one vertex per clique.
A union bound gives failure probability at most
$\exp(m\log k-c_*N)\le\eta_{\Delta,m}$, proving~\eqref{eq:amis-lb-coverage}
also for selections with fewer vertices. Our choice of $\ell$ satisfies
$\log\Delta=o(\ell)$, so
\[
 \frac{m\log(k+1)}{N}
   =\frac{\Delta\log(k+1)}{k\ell}\longrightarrow0
   \qquad(\Delta\to\infty),
\]
so $\eta_{\Delta,m}$ tends to zero exponentially in $N$ for sufficiently
large fixed $\Delta$. Removing parallel edges does not change the union of neighbors of $S$
in this bipartite part.  Relabeling also preserves the event.
\end{proof}

\begin{lemma}[Bounds on $|I\cap A|$ for every MIS $I$]
\label{lem:amis-lb-gap}
By Lemma~\ref{lem:amis-lb-coverage}, except with probability at most
$\eta_{\Delta,m}$, every MIS $I$ of a graph sampled from $\mathcal D_0$
satisfies $|I\cap A|\ge N/4$. Every independent set $I$ in every graph from
$\mathcal D_1$ satisfies $|I\cap A|\le N/8$.
Consequently any zero-error stateless MIS LCA satisfies
\begin{align}
 \Pr[\boldsymbol v_0\in
       I_{\mathcal A}(\boldsymbol G_0,\rv{r})]
    &\ge \frac14-\eta_{\Delta,m},
       \label{eq:amis-lb-gap-zero}\\
 \Pr[\boldsymbol v_1\in
       I_{\mathcal A}(\boldsymbol G_1,\rv{r})]
    &\le \frac18.
       \label{eq:amis-lb-gap-one}
\end{align}
\end{lemma}

\begin{proof}
For any graph $G$ from $\mathcal D_0$ and any MIS $I$, set $S\coloneqq I\cap B$.  Independence gives
$|S\cap C_j|\le1$ for each $j$.  Since $A$ is independent, independence
and maximality together imply the identity
\begin{equation}
 I\cap A=A\setminus N_G(S).
 \label{eq:amis-lb-maximality-identity}
\end{equation}
Indeed, a vertex on the right that were excluded from $I$ would have no
neighbor in $I$.  The reverse inclusion follows from independence.
Apply Lemma~\ref{lem:amis-lb-coverage}.

In $\mathcal D_1$, an independent set contains at most one vertex from
each of the $N/8$ prescribed copies of $K_8$.

For a graph $G$, its list orders, and the vertex sets and partitions used
in its construction, fix a tape $r$ for which the LCA is correct. The query
vertex is uniform on $A$ and its answer is the
membership bit in one fixed set $I_{\mathcal A}(G,r)$. Averaging
the probability that the query vertex belongs to $I_{\mathcal A}(G,r)$
over the graph and the tape gives
\eqref{eq:amis-lb-gap-zero}--\eqref{eq:amis-lb-gap-one}.  In \eqref{eq:amis-lb-gap-zero} we used the slightly weaker bound
$(1-\eta_{\Delta,m})/4\ge1/4-\eta_{\Delta,m}$.
\end{proof}

The uniform choice from the hidden set $A$ is essential. The last
argument would not give these bounds for a vertex
with a predesignated label that the algorithm could always prioritize.

\subsection{Adaptive transcript coupling}
\label{subsec:amis-lb-coupling}

We show that few probes cannot distinguish the two distributions.
For a deterministic adaptive procedure $\mathcal B$ using at most $q$
probes on an input sampled from $\mathcal D_i$, let $\boldsymbol T_i$
record the label of the query vertex $\boldsymbol v_i$, the procedure's
oracle probes and their replies, and any final output. The procedure is
given the label of $\boldsymbol v_i$ and may know $n,\Delta,k,\ell,m$.
Fixing the shared random tape of an LCA gives such a deterministic
procedure. The bounds below hold for every such $\mathcal B$, so they
can be averaged over the tape to apply to randomized LCAs.

For random objects $\boldsymbol X,\boldsymbol Y$, we write
\[
 d_{\mathrm{TV}}(\boldsymbol X,\boldsymbol Y)
 \coloneqq\sup_E\left|\Pr[\boldsymbol X\in E]-\Pr[\boldsymbol Y\in E]\right|
\]
for the total-variation distance between their distributions. Any joint
construction with these marginals gives
$d_{\mathrm{TV}}(\boldsymbol X,\boldsymbol Y)
 \le\Pr[\boldsymbol X\ne\boldsymbol Y]$.
In particular, bounding transcript distance bounds the difference in
the probabilities of returning $1$.

\begin{lemma}[Adaptive transcript coupling]
\label{lem:amis-lb-coupling}
For all sufficiently large $\Delta$ and all integers $q\ge1$,
\begin{equation}
 d_{\mathrm{TV}}(\boldsymbol T_0,\boldsymbol T_1)
 \le C\frac{q}{\Delta^{3/2}}+\rho_{\Delta,q}(m),
 \qquad
 \rho_{\Delta,q}(m)\coloneqq\min\{1,\frac{K_{\Delta}(q+1)^2}{m}\},
 \label{eq:amis-lb-coupling}
\end{equation}
where $C$ is absolute and $K_{\Delta}$ depends only on $\Delta$.
\end{lemma}

We prove the lemma through three comparisons:
\[
 \boldsymbol T_0\ \longleftrightarrow\ \boldsymbol T_0^*
 \ \longleftrightarrow\ \boldsymbol T_1^*
 \ \longleftrightarrow\ \boldsymbol T_1.
\]
Here $\boldsymbol T_i^*$ is the transcript of an exploration that creates
a new clique or singleton whenever it follows an unpaired half-edge.
The two outer comparisons each cost $O_{\Delta}((q+1)^2/m)$ in distance,
accounting for sampling from a finite graph. The middle comparison
couples the two explorations and costs $O(q/\Delta^{3/2})$.
The outer comparisons expose extra edges to check degrees after
simplification; that extra information is not used in the middle coupling.

\subsubsection{The exploration processes}
\label{subsubsec:amis-lb-blocks}

For now assume $n>2q+1$. We define the exploration processes whose
transcripts are $\boldsymbol T_0^*$ and $\boldsymbol T_1^*$.

\paragraph{Blocks and initial state.}
We call each prescribed $K_k$, each singleton of
$A$ in the $\mathcal D_0$ construction, and each prescribed $K_8$ in the
$\mathcal D_1$ construction a block. The exploration creates a new block
whenever an unpaired half-edge is revealed. Here \emph{unpaired} means
that the other endpoint has not yet been chosen. Internal clique edges
already exist and are kept exactly.
The oracle implementing this process keeps these blocks in its internal state.
Its replies do not report which block contains a vertex or whether that vertex
belongs to $A$ or $B$. The process starts with a block in $A$ and
assigns one of its vertices a uniformly chosen label in $[n]$ as the
query vertex. All other vertices are initially unlabeled.

\paragraph{Assigning vertex labels.}
The procedure may specify any vertex label in its oracle probes. When
it specifies a label that has not yet been assigned to a vertex in the
exploration, start a new block. Assign that label to a vertex of $A$ with
probability $N/n=\ell/(\Delta+\ell)$, and to a vertex of $B$ otherwise. When
an edge reaches an unlabeled vertex, assign a uniform unused label.
Creating a block does not label all its vertices: only the query vertex
and vertices specified or returned in probes receive labels. Each probe
adds at most two labels, so $n>2q+1$ suffices.

\paragraph{Pairing half-edges.}
The destination of an unpaired half-edge depends on its source vertex:
\begin{itemize}
\item At a vertex of $A$, it leads to a new block in $B$ in both explorations.
\item At a vertex of $B$, it leads to a new block in $A$ in the
$\mathcal D_0$ exploration. In the $\mathcal D_1$ exploration, it leads
to a new block in $B$ with probability $7/\Delta$ and in $A$ otherwise.
\end{itemize}
These choices are independent for each unpaired half-edge.
At the new block, choose a uniform
half-edge and pair it to the source half-edge. The remaining unpaired
half-edges retain the stated distributions.

\paragraph{Answering probes.}
Every vertex has degree $\Delta$, and its adjacency-list order is sampled
independently and uniformly, on demand. An \emph{unassigned list position}
is a position to which no incident edge has yet been assigned; the edge
itself may already exist, as for a clique edge. When a neighbor probe specifies
a list position with no assigned edge, select uniformly from the
incident edges not yet assigned to a position in that list. Also choose
the position of this edge in the other endpoint's adjacency list
uniformly among its unassigned positions. This position at the other
endpoint is recorded for the analysis and is not returned to the procedure.
A probe at an assigned position
returns the previously assigned neighbor label. A degree probe returns
$\Delta$, and a neighbor probe with an out-of-range index returns null.
Write $\boldsymbol T_i^*$ for the transcript observed by $\mathcal B$ in
this exploration. As in $\boldsymbol T_i$, it records only the label of
the query vertex, the oracle probes and their replies, and any final
output.
This oracle describes an exploration, not an
$n$-vertex input graph.

\subsubsection{Comparison with the input graph}
\label{subsubsec:amis-lb-finite}

We first bound the distance between $\boldsymbol T_i$ and
$\boldsymbol T_i^*$ for each $i\in\{0,1\}$.

\begin{lemma}[Comparison with the input graph]
\label{lem:amis-lb-finite}
For fixed $\Delta$ and all $q,m$ with $n>2q+1$,
\[
 d_{\mathrm{TV}}(\boldsymbol T_i,\boldsymbol T_i^*)
 \le\min\{1,\frac{K'_{\Delta}(q+1)^2}{m}\},\qquad i\in\{0,1\},
\]
where $K'_{\Delta}$ depends only on $\Delta$.
\end{lemma}

\begin{proof}
\emph{Step 1: expose the half-edges needed to check degrees.}
For input graphs sampled from $\mathcal D_i$, reveal the random half-edge
pairings only as they are needed, and assign labels according to the
uniform bijection. The blocks may be fixed before labels are assigned:
the uniform bijection also produces the required uniform $K_8$
partition. The additional block and half-edge information exposed below
is recorded only for the analysis. It is not appended to
$\boldsymbol T_i$ or $\boldsymbol T_i^*$ or returned as additional data
to $\mathcal B$.
We expose all half-edge partners in an encountered block to check that
simplification leaves its degrees unchanged: even an unprobed parallel
edge could change a degree reply.
In both the exploration of the input graph and the $\mathcal D_i$
exploration, whenever the procedure specifies a vertex in a probe or
obtains it as a neighbor reply, expose the partner of every half-edge in
that vertex's block, and record the block containing each partner's vertex. Except
for the query vertex, keep vertices that have not appeared in these
probes or replies unlabeled. Do not expose a newly recorded block's
other half-edge pairings until the procedure specifies or obtains a vertex
in that block.
Declare failure if an edge formed by pairing half-edges leads back to a
recorded block, except along an already exposed edge, or if the procedure specifies a
label that has not yet been assigned to a vertex in the exploration,
and its vertex in the input graph belongs to a recorded block.

\emph{Step 2: bound the probability of disagreement.}
Including the query vertex, at most $2q+1$ vertices appear in the
procedure's probes and replies. Each block has at
most $\Delta$ vertices and $\Delta^2$ half-edges, so this extra exposure
requires $O_{\Delta}(q+1)$ vertices, half-edges, and random choices.  The
available sets of vertices and half-edges have size $\Theta_{\Delta}(m)$.
At each exposure or assignment, the corresponding failure event just
described therefore has conditional probability $O_{\Delta}((q+1)/m)$.
When the procedure specifies a label that has not yet been assigned to
a vertex in the exploration, the conditional probability that its
vertex belongs to $A$ differs from $\ell/(\Delta+\ell)$ by the same amount.
In the $\mathcal D_1$ construction, suppose we have learned for
$h=O_{\Delta}(q+1)$ half-edges of $B$ whether they belong to the $7N$ half-edges
selected to form $B$--$B$ edges, and $s$ of them belong to this set.
The next half-edge whose membership is revealed belongs to the set
with probability
\[
 \frac{7N-s}{N\Delta-h}=\frac7\Delta+O_{\Delta}(\frac{q+1}{m}).
\]
The remaining matchings are uniform among pairings consistent with
whether each half-edge belongs to an $A$--$B$ or $B$--$B$ edge. Outside
recorded blocks, vertices that have not been assigned labels can be
permuted without changing the exposed information. Labels assigned to
these vertices and list positions assigned at the other endpoints of
revealed edges have exactly the uniform distributions used in the
$\mathcal D_i$ exploration.
Couple each pair of Bernoulli choices of whether a vertex or partner
lies in $A$ or $B$ so that their disagreement probability equals the
absolute difference of their success probabilities. As long as these choices
agree and no recorded block is revisited, use the same uniform labels
and list positions in both processes. A union bound over the
$O_{\Delta}(q+1)$ exposures and assignments, each with disagreement or
failure probability $O_{\Delta}((q+1)/m)$, gives a total probability
$O_{\Delta}((q+1)^2/m)$. These conditional bounds hold for every label not
yet assigned to a vertex and every
exposure history before failure. They hold when
$m$ exceeds a sufficiently large $\Delta$-dependent multiple of $q+1$; otherwise enlarge
$K'_{\Delta}$ and use the bound $1$.

\emph{Step 3: verify that the oracle replies agree.}
If no failure occurs, all edges formed by pairing half-edges incident to a
block containing a vertex specified or returned in a probe lead to distinct
other blocks. Thus deleting loops and repeated edges leaves the degree of every such
vertex equal to $\Delta$, even when the procedure has not probed all its
list positions.
Generate independent uniform permutations of incident half-edges before
simplification. At vertices incident to no loops or parallel edges, use
these permutations as neighbor lists. At all other vertices, draw
independent uniform permutations of the distinct neighbors after
deletion. These list orders have the required distribution for the simple
graph and agree with the lists in the $\mathcal D_i$ exploration until failure.
This proves the comparison also for degree probes.
\end{proof}

The extra exposure is used only in this comparison.  We now couple
the $\mathcal D_0$ and $\mathcal D_1$ explorations using their on-demand rules.

\subsubsection{Coupling the exploration processes}
\label{subsubsec:amis-lb-marks}

We construct a coupling of $\boldsymbol T_0^*$ and $\boldsymbol T_1^*$.
Until the coupling stops, vertices with the same assigned label
correspond. At corresponding vertices, the same list positions are
assigned, with the same neighbor labels. We maintain this agreement when assigning new
labels and list positions. Consequently, probes at already assigned
positions, degree probes, and probes with out-of-range indices have
identical replies. The rules below handle unassigned positions.

\paragraph{Marks and recorded information.}
Run the $\mathcal D_0$ exploration. At each vertex
$a\in A$ in this exploration, independently choose a uniform
seven-element set $\boldsymbol M_a\subseteq[\Delta]$ of adjacency-list
positions to mark. The $\mathcal D_0$ exploration does not use these marks
to generate probes or replies, and continues on its own randomness
after the coupling stops. Its entire execution is therefore independent
of the marks.

The joint history records both partial explorations: which blocks
contain their vertices, exposed edges, whether an endpoint lies in $A$
or $B$ whenever that information has been determined, assigned labels
and list positions (including positions at the other endpoints of revealed
edges), and mark sets sampled so far, together with the procedure's probes
and replies. It includes
only the on-demand information generated by this coupling; the extra
exposure used in the comparison with the input graph is not included.
This joint history is kept for the analysis and is not supplied to
$\mathcal B$.

\paragraph{Initialization and new labels.}
Assign the same label to the query vertex in both explorations. When
the procedure specifies a label that has not yet been assigned to a
vertex, use the same choice between $A$ and $B$ for that vertex in both
explorations.
The resulting vertices are handled by the first two cases below.
The third case is created when a marked position is probed in the second case.

\paragraph{Case 1: corresponding cliques in $B$.}
Whenever both explorations create a new clique in $B$ at
the same step, identify their corresponding vertices and
half-edges, and generate identical list permutations on demand. All
internal edges of these two cliques then agree.
When an unpaired half-edge at such a clique is revealed, the
$\mathcal D_0$ exploration reaches a new vertex $a\in A$. Let $\boldsymbol J$ be the position of this edge
in $a$'s list. It is uniform in $[\Delta]$, independently of
$\boldsymbol M_a$. If $\boldsymbol J\notin\boldsymbol M_a$, the
$\mathcal D_1$ exploration also reaches a new vertex of $A$ corresponding
to $a$. We use the same $\boldsymbol J,\boldsymbol M_a$ for these two vertices.
If $\boldsymbol J\in\boldsymbol M_a$, generate the $B$ endpoint in the
$\mathcal D_1$ exploration and stop coupling. This happens with
probability $7/\Delta$, exactly the required probability of reaching $B$.

\paragraph{Case 2: corresponding vertices in $A$.}
At a vertex $a\in A$ in the $\mathcal D_0$ exploration whose counterpart
in the $\mathcal D_1$ exploration also lies in $A$, put the latter vertex's
seven $K_8$ edges at the positions $\boldsymbol M_a$. Reveal their uniform order as the
positions are probed. An unassigned unmarked position leads to a new
clique in $B$ on each side, with vertices and half-edges identified as
above. An unassigned marked position leads to a new clique $C\subseteq B$
in the $\mathcal D_0$ exploration and a previously unlabeled vertex
of the same $K_8$ as the counterpart of $a$ in the
$\mathcal D_1$ exploration. Give the newly reached vertex in each
exploration the same uniform unused label and the same uniform position
for the revealed edge in its adjacency list. Different marked positions at
$a$ reach different members of this same $K_8$; their mutual edges are retained.

\paragraph{Case 3: a clique first reached through a marked position.}
For each such clique $C$ in the $\mathcal D_0$ exploration, let $x_C$
be the vertex of $A$ newly reached in the $\mathcal D_1$ exploration.
We maintain the following correspondence until stopping. Each labeled
vertex of $C$ corresponds to the vertex of the same label in the other
exploration. These latter vertices consist of $x_C$ and vertices in
new cliques in $B$, all of whose labeled vertices correspond to
vertices of $C$. Assigned positions and neighbor labels agree at corresponding
vertices, including positions at the other endpoints retained in the
analysis. Initially only the entry vertex of $C$ corresponds to $x_C$;
the next rule extends this correspondence.

When the procedure probes an unassigned position at a vertex of $C$,
independently choose a uniform remaining incident edge at each of the
two vertices with the same label, treating unpaired half-edges as
incident edges. Stop if either choice is an unpaired half-edge at $B$,
an additional $K_8$ edge at $x_C$, or an unexposed edge to an already
labeled vertex. Otherwise the newly reached vertex in each exploration
is unlabeled: assign both the same uniform unused label and the same
uniform position for the revealed edge in their lists. The new vertex
in the $\mathcal D_0$ exploration lies in $C$; its counterpart lies in
a clique in $B$, newly created if the edge leaves $x_C$. The revealed
edges between vertices of $C$, and those between their counterparts,
therefore form a tree in each exploration. Already assigned positions
are answered identically.

Figure~\ref{fig:amis-lb-coupling} shows this correspondence after the
edges $ax,xy,xz$ have been revealed. In the notation here, $x_C$ is
the vertex labeled $x$ in the $\mathcal D_1$ exploration. The vertices
$x,y,z$ of $C$ correspond to the equally labeled vertices on the
other side; $a$ is outside $C$. Assigned list positions,
including those at the other endpoints retained in the analysis,
also agree.

After the coupling stops, continue each exploration according to its
conditional distribution given its recorded state, including all assigned
list positions and the recorded memberships of vertices in $A$ or $B$.
No input is rejected or resampled.

\begin{lemma}[Validity of the coupling]\label{lem:amis-lb-coupling-validity}
The construction gives each exploration its prescribed distribution.
The entire $\mathcal D_0$ execution is independent of the marks.
If the coupling does not stop, then
$\boldsymbol T_0^*=\boldsymbol T_1^*$.
\end{lemma}

\begin{proof}
We first check the choices of edges and list positions in each case.
In Case 1, corresponding $B$ cliques use identical uniform list
permutations. For an edge leaving such a clique, $\boldsymbol J$ is
uniform in $[\Delta]$ and independent of $\boldsymbol M_a$, so
$\Pr[\boldsymbol J\in\boldsymbol M_a]=7/\Delta$.
This is the required probability of a $B$ endpoint in the
$\mathcal D_1$ exploration. Conditional on
$\boldsymbol J\notin\boldsymbol M_a$, $\boldsymbol J$ is uniform in
$[\Delta]$ and $\boldsymbol M_a$ is uniform among seven-element sets
avoiding $\boldsymbol J$, as required for an edge entering $A$.

In Case 2, at a vertex $a\in A$ in the $\mathcal D_0$ exploration
whose counterpart in the $\mathcal D_1$ exploration also lies in $A$,
the marks specify uniformly chosen positions for the latter vertex's seven
$K_8$ edges, with uniform order among those positions. If $a$ was
first reached from $B$ in Case 1, the conditioning just checked gives
the required distribution of these positions.

In Case 3, at vertices of a clique $C\subseteq B$ in the $\mathcal D_0$ exploration
first reached through a marked position and at their counterparts, incident
edges are sampled uniformly on each side. Use the label and the list
position for the revealed edge drawn in the $\mathcal D_0$ exploration
for the newly reached endpoint in each exploration. No additional list positions at these vertices are
fixed in advance; in particular, the remaining $K_8$ edges
at $x_C$ use its own uniform permutation. Only current and previously
exposed choices of the $\mathcal D_0$ exploration are used, so conditional on
the joint history, its unexposed permutations remain uniform subject to
the recorded assignments.
Continuing from the recorded states after stopping therefore preserves
both exploration distributions. The $\mathcal D_0$ exploration never
uses the marks to choose probes or replies and continues on its own
randomness, so its entire execution remains independent of the marks.

It remains to check agreement of the transcripts when the coupling
does not stop. The query labels agree initially. Given identical
probes and replies so far, $\mathcal B$ makes the same next probe or
returns the same output. Cases 1 and 2 assign identical labels and
list positions whenever they continue. Case 3 does the same when both
chosen edges lead to unlabeled vertices; all other choices cause
stopping. Already assigned positions and degree probes also have
identical replies. Induction over the probes proves
$\boldsymbol T_0^*=\boldsymbol T_1^*$ whenever there is no stopping.
\end{proof}

\subsubsection{Bounding the stopping probability}
\label{subsubsec:amis-lb-heavy}

We count probes that specify or return a vertex in a clique of the
$\mathcal D_0$ exploration first reached through a marked position.
For each clique $C\subseteq B$ encountered in the $\mathcal D_0$ exploration,
let $\boldsymbol W_C$ be the number of probes whose specified vertex or returned
neighbor lies in $C$. Let $\boldsymbol Z_C$ indicate that the first
vertex of $C$ was reached through a marked position at $A$.
The indicator $\boldsymbol Z_C$ is zero if $C$ was created when the
procedure specified a label not yet assigned to a vertex. Both
$\boldsymbol W_C$ and $\boldsymbol Z_C$ are defined over
the entire $\mathcal D_0$ execution, including after coupling stops.

\begin{lemma}[Expected probes in cliques reached through marked positions]
\label{lem:amis-lb-marked-work}
\begin{equation}
 \mathbb E\sum_C\boldsymbol Z_C\boldsymbol W_C
 \le\frac7\Delta\,\mathbb E\sum_C\boldsymbol W_C
 \le\frac{14q}{\Delta}.
 \label{eq:amis-lb-marked-work}
\end{equation}
\end{lemma}

\begin{proof}
Each probe contributes to $\boldsymbol W_C$ for at most two cliques $C$, so
$\sum_C\boldsymbol W_C\le2q$. Conditional on the entire
$\mathcal D_0$ execution, each $\boldsymbol W_C$ is determined. If $C$
was first reached from $A$, then
$\mathbb E[\boldsymbol Z_C\mid\text{the }\mathcal D_0\text{ execution}]
=7/\Delta$, since the marks are independent of that execution; for a
clique created when the procedure specifies a label not yet assigned to
a vertex, the conditional mean is zero.
Linearity of expectation gives~\eqref{eq:amis-lb-marked-work};
independence among the $\boldsymbol Z_C$ is not needed.
\end{proof}

Choose an integer threshold $1\le t\le \Delta/2$ before running the
explorations. We add the following stopping rule to the coupling: stop when
$t$ probes counted toward $\boldsymbol W_C$ have occurred for any clique
$C\subseteq B$ in the $\mathcal D_0$ exploration first reached through a
marked position.

After this additional stop, continue each exploration from its recorded
state as before. This does not change either exploration distribution.

\begin{lemma}[Stopping probability]\label{lem:amis-lb-stopping}
With the threshold $t$, the coupling satisfies
\begin{equation}\label{eq:amis-lb-stopping}
 \Pr[\text{the coupling stops}]
 \le O\!\left(\frac{q}{\Delta t}
       +\frac{q(t+\ell)}{\Delta^2}
       +\frac{q\ell}{\Delta^2}\right).
\end{equation}
\end{lemma}

\begin{proof}
\emph{1. Reaching the threshold.}
If this rule causes stopping, then $\boldsymbol Z_C=1$ and
$\boldsymbol W_C\ge t$ for at least one such clique $C$. Hence
$\sum_C\boldsymbol Z_C\boldsymbol W_C\ge t$.
By Markov's inequality and \eqref{eq:amis-lb-marked-work}, the probability
of stopping under this rule is at most $14q/(\Delta t)$.

\emph{2. An edge choice in Case 3.}
For each clique $C$ first reached through a marked position,
a probe counted toward $\boldsymbol W_C$ introduces
at most one vertex of $C$ and assigns at most one position at any
particular vertex of $C$, including the position of the edge by which
that vertex is first reached. Before the threshold, there are therefore
at most $t$ labeled vertices of $C$ and at most $t$ vertices corresponding to
them in the $\mathcal D_1$ exploration, with at most $t$ assigned positions per vertex.
At an unassigned list position, the coupling stops if the edge chosen in
either exploration is an unexposed edge between two already labeled
vertices of a clique in $B$
(at most $t$ choices), an unpaired half-edge at $B$ (at most $\ell$), or an
edge from $x_C$ to another vertex of its $K_8$ (at most $7$).
At least $\Delta-t$ positions remain unassigned at each of the two vertices,
so the conditional probability that either edge choice stops the coupling is at most
\[
 \frac{2(t+\ell+7)}{\Delta-t}=O\!\left(\frac{t+\ell}{\Delta}\right).
\]
Here we condition on the joint history before the probe. The number of
probes that specify a vertex in a clique of the $\mathcal D_0$ exploration
first reached through a marked position is at most
$\sum_C\boldsymbol Z_C\boldsymbol W_C$.
Whether the next probe specifies such a vertex is determined by the
joint history. Summing the conditional probabilities and taking
expectations, using \eqref{eq:amis-lb-marked-work}, bounds the probability
of stopping for one of these edge choices by
$O(q(t+\ell)/\Delta^2)$.

\emph{3. A half-edge pairing in Case 1.}
Consider the cliques in $B$ whose vertices and half-edges were
identified between the two explorations. When generating a reply at such a
clique requires pairing a half-edge, the $\mathcal D_1$ exploration reaches
$B$ instead of $A$ with probability $7/\Delta$, and the coupling stops. The
expected number of edges formed by pairing half-edges that are revealed by
probes at vertices of $B$ in the $\mathcal D_0$ exploration is
$O(q\ell/\Delta)$. The joint history used above may already fix the
positions assigned at the other endpoints of revealed edges, even when
those positions have not been probed. To
use exchangeability among \emph{unprobed} positions, we now condition
on less information: only the label of
the query vertex and the oracle probes and replies observed so far by
$\mathcal B$ in the $\mathcal D_0$ exploration. Permuting the unprobed positions
at a vertex leaves this information unchanged, even for adaptive probes. Thus,
after $h<\Delta/2$ distinct positions of a $B$ vertex have been probed, the
edge at an unprobed position is formed by pairing half-edges with
conditional probability at most
$\ell/(\Delta-h)\le2\ell/\Delta$. At most $2q/\Delta$ vertices reach
$\Delta/2$ probed positions, and each has at most $\ell$ edges formed by
pairing half-edges. This conditioning does not include list positions at
the other endpoints retained only in the analysis.
The resulting stopping probability is $O(q\ell/\Delta^2)$.

Apart from the threshold rule, Case 2 always continues, and
Cases 1 and 3 stop only under the conditions counted above.
A union bound over the three events gives~\eqref{eq:amis-lb-stopping}.
\end{proof}

\begin{proof}[Proof of Lemma~\ref{lem:amis-lb-coupling}]
First suppose $n>2q+1$. Choose $t=\lfloor\sqrt\Delta\rfloor$ in
Lemma~\ref{lem:amis-lb-stopping} to balance the first term with
$qt/\Delta^2$. Since $\ell=o(\sqrt\Delta)$, the total is
$O(q/\Delta^{3/2})$. By Lemma~\ref{lem:amis-lb-coupling-validity},
the transcripts agree whenever the coupling does not stop, so this
bounds $d_{\mathrm{TV}}(\boldsymbol T_0^*,\boldsymbol T_1^*)$.
Together with Lemma~\ref{lem:amis-lb-finite}, the triangle inequality gives
\begin{align*}
 d_{\mathrm{TV}}(\boldsymbol T_0,\boldsymbol T_1)
 &\le d_{\mathrm{TV}}(\boldsymbol T_0,\boldsymbol T_0^*)
      +d_{\mathrm{TV}}(\boldsymbol T_0^*,\boldsymbol T_1^*)
      +d_{\mathrm{TV}}(\boldsymbol T_1^*,\boldsymbol T_1)\\
 &\le \frac{Cq}{\Delta^{3/2}}+O_{\Delta}(\frac{(q+1)^2}{m}),
\end{align*}
which implies~\eqref{eq:amis-lb-coupling} after adjusting $K_{\Delta}$
and using $d_{\mathrm{TV}}\le1$.  If $n\le2q+1$, enlarge $K_{\Delta}$ so that
$\rho_{\Delta,q}(m)=1$. All bounds hold for every fixed value of the shared
tape; averaging therefore gives the same bound with that tape included
in the observation.
\end{proof}

\subsection{From transcript distance to a probe lower bound}
\label{subsec:amis-lb-reduction}

We truncate the LCA and compare its probability of returning $1$ under
$\mathcal D_0$ and $\mathcal D_1$. By Lemma~\ref{lem:amis-lb-gap},
these probabilities differ by at least a positive constant before
truncation. Since few probes cannot distinguish $\mathcal D_0$ from
$\mathcal D_1$, truncation must occur with constant probability.

\begin{proof}[Proof of Theorem~\ref{thm:arbitrary-mis-lower}]
Put $q\coloneqq\lfloor a\Delta^{3/2}\rfloor$, where $a>0$ is
small enough that $Ca\le1/64$ in Lemma~\ref{lem:amis-lb-coupling}.
Take $\Delta$ sufficiently large and then an admissible $m$ such that
$\rho_{\Delta,q}(m)\le1/64$ and $\eta_{\Delta,m}\le1/32$.  This choice of
$m$ is independent of the algorithm and its tape. For every procedure
using at most $q$ probes, the transcript distributions under
$\mathcal D_0$ and $\mathcal D_1$ then have total-variation distance
at most $1/32$, also after averaging over the shared tape.

Run $\mathcal A$ until it answers or requests its $(q+1)$st probe;
in the latter case return $0$.  Let $\tau$ be its truncation probability
under $\mathcal D_0$, including the tape. Only finitely many graphs,
list orders, and query vertices can occur under $\mathcal D_0$ or
$\mathcal D_1$. Thus there is one event of probability one over the tape
on which the LCA is correct for all these choices.
By Lemma~\ref{lem:amis-lb-gap}, the probabilities $p_i$ that the truncated
procedure returns $1$ under $\mathcal D_i$ satisfy
\[
 p_0\ge\frac14-\eta_{\Delta,m}-\tau,\qquad p_1\le\frac18.
\]
Since $p_0-p_1\le1/32$, we obtain
\begin{equation}
 \Pr_{\mathcal D_0,\rv{r}}\!\left[
 Q_{\mathcal A}(\boldsymbol G_0,\boldsymbol v_0;
                \rv{r})>q\right]
 \ge\frac18-\eta_{\Delta,m}-\frac1{32}\ge\frac1{16}.
 \label{eq:amis-lb-distributional-tail}
\end{equation}
Averaging over the graph, its list orders, and the query vertex sampled
from $\mathcal D_0$ yields a graph $G$, its list orders, and a query vertex
$v$, all chosen before the shared random tape is sampled, for which the
probability over $\rv{r}$ alone is at least $1/16$.
For large $\Delta$, $q\ge a\Delta^{3/2}/2$.  This proves the theorem with
$c=a/2$ and $c_0=1/16$; the expectation bound follows from
$\mathbb E Q\ge q\Pr[Q>q]$.
\end{proof}


\section*{Acknowledgements}

We thank Sayan Bhattacharya for useful discussions.

\section*{AI assistance}

We used ChatGPT 5.6 Astra through interactive exchanges to develop
the proofs and to draft and revise the manuscript.
For the RGMIS upper bound, we initially asked the model to seek
a superpolynomial lower bound in $\Delta$ by proposing candidate
hard instances. We then asked it to find an analysis establishing
polynomial probe complexity for all of the proposed instances.
For the weighted sum lemma (Lemma~\ref{lem:partition}), we asked
the model for several proofs and selected the one we considered
simplest.
For the lower bound for general MIS LCAs, we provided hints for
the instance construction, after which the model generated
the lower-bound argument. The authors substantially revised
the presentation of the model's outputs for clarity and readability.
The authors take responsibility for all mathematical claims,
proofs, and the final text.

\bibliographystyle{plain}
\bibliography{references}

\clearpage
\appendix
\section{Bounds on \texorpdfstring{$u_5$ and $w_5$}{u5 and w5}}\label{sec:continuous-coefficients}

At $s=5$, eliminating the auxiliary quantity $\rv{D}$ in
Section~\ref{sec:cutoff-combination} needs the bounds $p_5<1$ and
$\kappa_5\ge1/160$. Since $p_5=5u_5$ and
$\kappa_5=\ln4-1-5w_5$, we verify the corresponding bounds on
$u_5$ and $w_5$ here. The first makes the right side of
$\kappa_5\rv{X}\le p_5\rv{L}_2+(1-p_5)\rv{L}_1$
in~\eqref{eq:convex-log} a convex combination; the second leaves a
coefficient of at least $1/160$
on the sum $\rv{X}$ of fifth powers of elimination times over nonroot
evaluated vertices.

\begin{lemma}\label{lem:continuous-coefficients}
The integrals
\[
 u_5\coloneqq 5\int_0^1
       \frac{\lambda^4\ln\frac{1}{\lambda}}{\ln(1+4\lambda)}\,d\lambda,
 \qquad
 w_5\coloneqq 5\int_0^1
       \frac{\lambda^4\ln^2\frac{1}{\lambda}}{\ln(1+4\lambda)}\,d\lambda
\]
satisfy
\[
 0<u_5<\frac15,\qquad \ln4-1-5w_5\ge\frac1{160}.
\]
\end{lemma}

\begin{proof}
For $0<b\le4$, we first establish
\begin{equation}\label{eq:log-reciprocal}
 \frac1{\ln(1+b)}\le\frac1b+\frac12-\frac b{48}.
\end{equation}
Set $z\coloneqq b/(b+2)$, so $0<z\le2/3$ and $1+b=(1+z)/(1-z)$.
The positive-term series
\[
 \ln\frac{1+z}{1-z}=2\left(z+\frac{z^3}{3}+\frac{z^5}{5}+\cdots\right)
 \qquad(0<z<1)
\]
gives $\ln(1+b)\ge2z(1+z^2/3)$. Its reciprocal is therefore at most
\[
 \frac1b+\frac12-
       \frac{b(b+2)}{8b^2+24b+24}
 \le\frac1b+\frac12-\frac b{48}.
\]
The last step follows from
$48(b+2)-(8b^2+24b+24)=8(9+3b-b^2)>0$ on $[0,4]$.

Using \eqref{eq:log-reciprocal} with $b=4\lambda$ and, for $m>0$, the identities
$\int_0^1\lambda^{m-1}\ln(1/\lambda)\,d\lambda=m^{-2}$ and
$\int_0^1\lambda^{m-1}\ln^2(1/\lambda)\,d\lambda=2m^{-3}$, we obtain
\[
 u_5\le\frac1{10}+\frac5{64}=\frac{57}{320}<\frac15,
 \qquad
 w_5\le\frac1{25}+\frac5{128}-\frac5{1296}.
\]
For $u_5$ we dropped the negative contribution $-5/432$; for $w_5$
we retain the correction to obtain a positive lower bound on $\kappa_5$.
The integrand defining $u_5$ is positive on $(0,1)$, so $u_5>0$.
The first two terms of the same series give a lower bound on $\ln2$
when $z=1/3$, and hence
$\ln4>112/81$. Therefore
\[
 \ln4-1-5w_5>
 \frac{112}{81}-1-\frac{253}{640}+\frac{25}{1296}
 =\frac{347}{51840}>\frac1{160}.
\]
\end{proof}

\end{document}